\documentclass[12pt]{article}

\usepackage{scicite}
\usepackage{graphicx}
\usepackage{enumerate}

\usepackage{times}
\usepackage{color}
\usepackage{lineno}

\def\thline{\noalign{\hrule height 1pt}}

\makeatletter
\renewcommand{\@cite}[2]{[#1\if@tempswa , #2\fi]}
\makeatother

\newenvironment{sciabstract}{%
\begin{quote} \bf}
{\end{quote}}

\title{\vspace{-14mm}The limits of roly-poly-like stabilization in bipedal walking\vspace{-2mm}}

\author
{Ryo Iba$^{1\dagger}$, Mau Adachi$^{2\dagger}$, Yasuhiro Takahashi$^{2}$, Soki Okamoto$^{2}$,\\
Nozomi Tomita$^{2}$, Yuichi Ambe$^{2, 3}$, Shinya Aoi$^{2\ast}$\vspace{-3mm}\\
\\
\normalsize{$^{1}$ Department of Aeronautics and Astronautics, Graduate School of Engineering,}\\
\normalsize{Kyoto University, Kyoto daigaku-Katsura, Nishikyo-ku, Kyoto 615-8540, Japan.}\\
\normalsize{$^{2}$ Department of Mechanical Science and Bioengineering, Graduate School of Engineering}\\
\normalsize{Science, The University of Osaka, 1-3 Machikaneyama, Toyonaka, Osaka 560-8531, Japan.}\\
\normalsize{$^{3}$ Smart Innovation Program, Graduate School of Advanced Science and Engineering,}\\
\normalsize{Hiroshima University, 1-4-1 Kagamiyama, Higashi-Hiroshima, Hiroshima 739-8527, Japan.\vspace{-3mm}}\\
\\
\normalsize{$\dagger$Equal contribution}\\
\normalsize{$^\ast$E-mail: aoi.shinya.es@osaka-u.ac.jp\vspace{-4mm}}
}

\date{}

\begin{document}


\baselineskip24pt


\maketitle



\begin{sciabstract}

During human walking, the lines of action of ground reaction forces approximately intersect at a virtual pivot point (VPP) above the centre of mass, generating a restoring effect on upper-body posture analogous to that of a roly-poly toy.
However, why the VPP is formed within a limited height range remains unclear.
Here, using a bipedal walking model, we identify an upper limit to VPP height for postural stabilization.
By reducing the model to a Mathieu equation, we demonstrate that exceeding this limit destabilizes posture through parametric resonance induced by periodic ground reaction forces. This mechanism predicts that increasing step period narrows the stable range of VPP heights and lowers its upper limit.
Human walking experiments at constant speed revealed overall decreases in both VPP height and its variability with increasing step period, consistent with this prediction.
Our findings reveal a fundamental mechanical limit to restoring-force-based postural stabilization during periodic locomotion.
\end{sciabstract}








\newpage
\clearpage

\section*{Introduction}


During evolution, humans transitioned from quadrupedal to upright bipedal locomotion.
Compared with quadrupedal locomotion, upright bipedal locomotion is mechanically more prone to instability because the body's centre of mass (CoM) is located higher above the ground and the body is supported by fewer limbs.
During walking in particular, leg movements and ground reaction forces continuously exert mechanical effects on the upper body, requiring appropriate regulation of trunk posture to maintain an upright posture and achieve stable locomotion.
Various mechanisms have been proposed to stabilize posture during human upright bipedal walking, including regulation of foot placement, joint torques in the stance leg, and whole-body angular momentum~\cite{bib_bruijn1, bib_vlutters1, bib_vlutters2, bib_vanleeuwen1}.
However, the mechanical and control principles underlying postural stabilization during walking remain incompletely understood.
Among the mechanisms proposed in recent years, a mechanism in which ground reaction forces are appropriately regulated to stabilize upper-body posture has attracted increasing attention.

\begin{figure*}[!t]
\begin{center}
	\includegraphics[width=160mm]{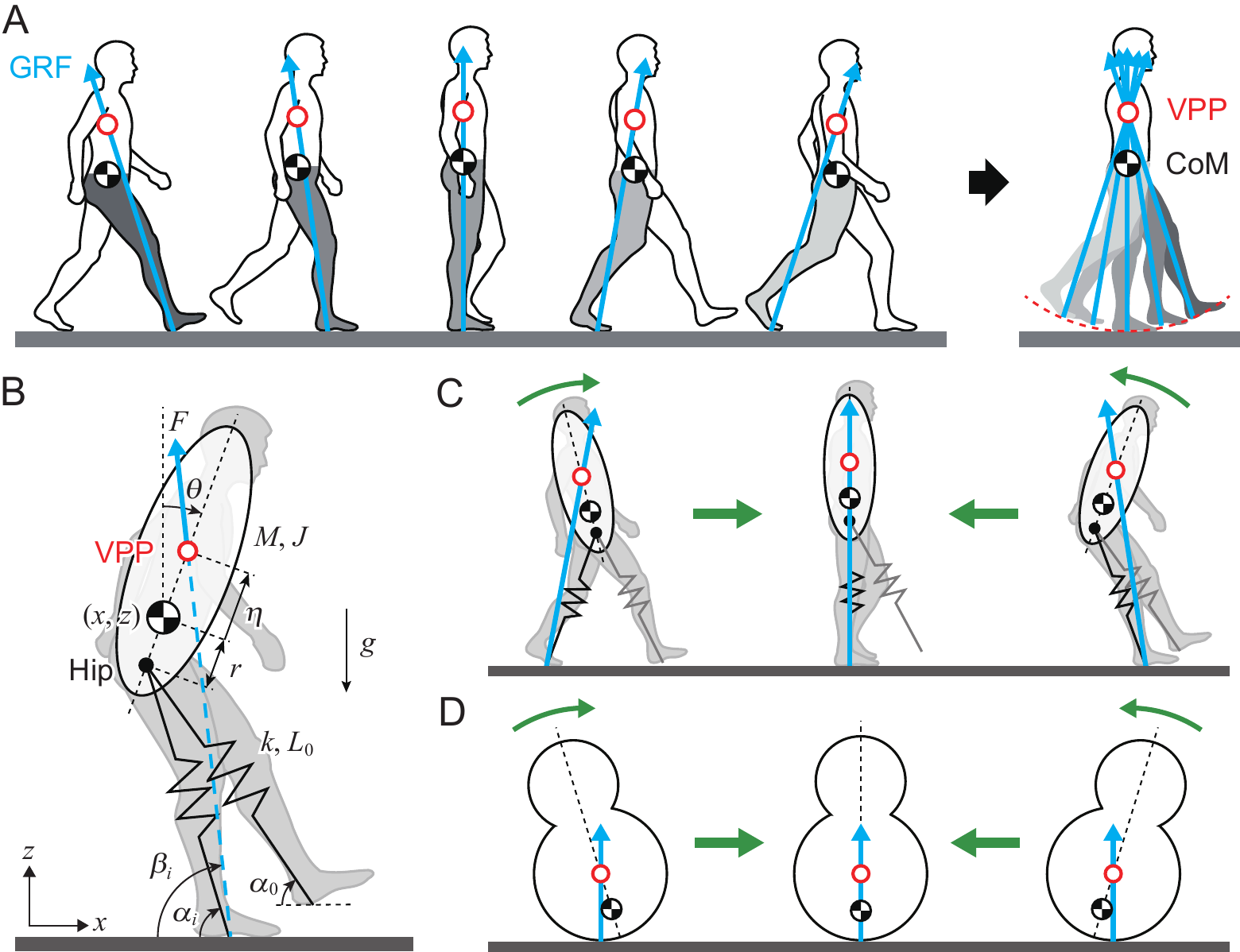}\vspace{-0mm}

\caption{The VPP and its mechanism for postural stabilization. A. VPP observed during human walking. B. Walking model incorporating VPP control. C. Stabilization of upper-body posture through VPP control. D. Postural stabilization in a roly-poly toy.}\vspace{-0mm}
\label{VPPmodel}
\end{center}
\end{figure*}

During human walking, when the lines of action of the ground reaction forces at different instants are superimposed relative to the CoM, they approximately intersect at a point above the CoM. This point is referred to as the Virtual Pivot Point (VPP) (Fig.~\ref{VPPmodel}A)~\cite{bib_maus1, bib_mohseni1}. Mathematical models have shown that directing the ground reaction force towards the VPP (VPP control) can stabilize upper-body posture during walking (Fig.~\ref{VPPmodel}B,C)~\cite{bib_maus1}. This stabilization can be understood through a mechanical analogy with a roly-poly toy, which returns to its upright posture after being perturbed (Fig.~\ref{VPPmodel}D), or with a virtual pendulum in which the upper body is suspended from the VPP. The mechanical structure associated with the VPP has therefore attracted attention as an important principle for explaining postural stabilization during human bipedal locomotion.

The VPP has been observed not only during normal forward walking but also across a variety of locomotor conditions, including walking on slopes~\cite{bib_firouzi2, bib_vielemeyer4}, walking with a forward-leaning posture~\cite{bib_muller1}, backward walking and handstand walking~\cite{bib_vielemeyer3}, and running~\cite{bib_drama2, bib_firouzi3, bib_karagoz1}.
The VPP has also been investigated during walking in older adults~\cite{bib_firouzi1} and in individuals with characteristic alterations in motor function, including Parkinson's disease~\cite{bib_scholl1} and Down syndrome~\cite{bib_vielemeyer2}.
Walking-assistance systems that exploit its mechanical principle have also been developed~\cite{bib_barazesh1, bib_firouzi4, bib_firouzi5, bib_mahmoudi1, bib_sharbafi1, bib_zhao1}.
Moreover, the VPP is not unique to humans but has been observed during bipedal locomotion in various animals, including monkeys~\cite{bib_blickhan1, bib_blickhan2} and birds~\cite{bib_andrada1, bib_blickhan3, bib_drama1, bib_maus1}.
Similar concepts may also apply to quadrupedal locomotion~\cite{bib_andrada2, bib_maus1}, suggesting that the VPP may represent a common principle of postural stabilization across animal locomotion.


If VPP-based postural stabilization is viewed simply as a restoring mechanism analogous to that of a roly-poly toy, one might expect posture to remain stable regardless of VPP height, as long as the VPP is located above the CoM.
However, measurements of human walking show that, although the VPP is indeed formed above the CoM, its height is confined to a limited range.
Why, then, is the VPP confined to this range rather than being freely formed at higher positions above the CoM?
This raises the possibility that VPP-based postural stabilization is subject to a mechanical limit that constrains its height.


Here, using a mathematical model, we show that there is an upper limit to the VPP height at which upper-body posture can be stabilized during walking, and that exceeding this limit destabilizes posture despite the roly-poly-like restoring effect of the VPP.
We further show that the equation of motion governing upper-body posture can be reduced to a Mathieu equation with periodic coefficients, revealing that the destabilization associated with increasing VPP height arises from parametric resonance.
Thus, although the VPP provides a mechanical restoring effect on upper-body posture, its interaction with the intrinsic periodicity of walking creates a mechanism by which posture becomes unstable when the VPP exceeds a certain height.
Finally, measurements of human walking reveal changes in VPP height and its variability with step period that are consistent with the model predictions, suggesting that this mechanical constraint may contribute to the stabilization of upper-body posture during human walking.

\newpage
\clearpage

\section*{Results}

\subsection*{Existence of an upper limit to VPP height}


We used the TSLIP model (spring-loaded inverted pendulum model with trunk)~\cite{bib_maus1} to describe human walking (Fig.~\ref{VPPmodel}B).
The model consists of a trunk moving in the sagittal plane and two legs with spring-like properties.
To stabilize upper-body posture during walking, a VPP was placed on the body axis, defined as the line connecting the CoM and the hip joint, and the ground reaction force acting on each leg was directed through the VPP.
The VPP position was represented by the signed distance $\eta$ along the body axis from the CoM, with the direction towards the head defined as positive.
Thus, $\eta<0$ indicates that the VPP is located below the CoM, whereas $\eta>0$ indicates that it is located above the CoM.
In addition to the VPP height $\eta$, the leg stiffness $k$ and touchdown angle $\alpha_0$ are the main parameters of the model.

\begin{figure*}[!t]
\begin{center}
\vspace{-2mm}
	\includegraphics[width=160mm]{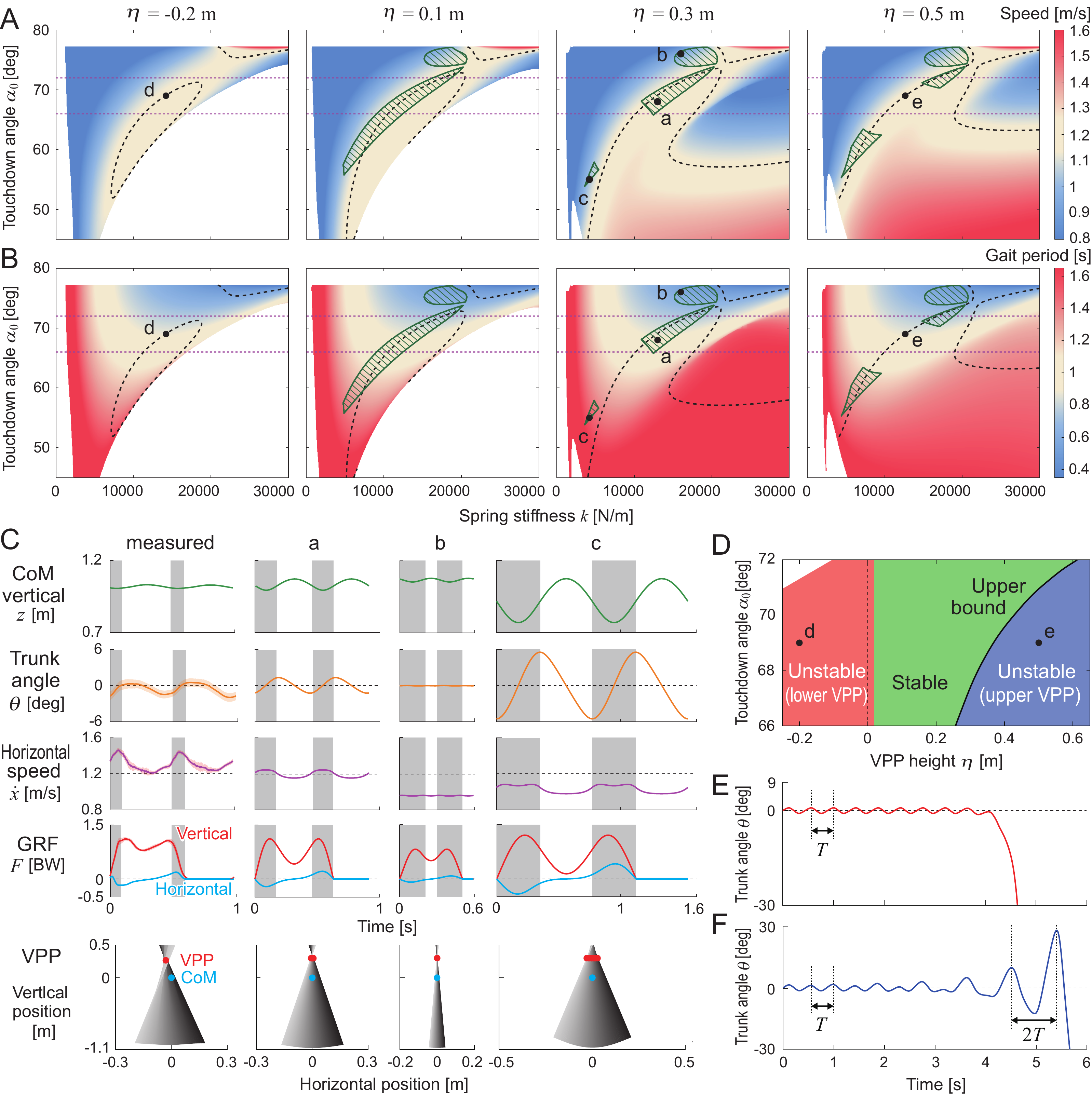}\vspace{-3mm}

\caption{Periodic solutions for different touchdown angles $\alpha_0$, leg stiffnesses $k$, and VPP heights $\eta$. A. Walking speed at $\eta=-0.2$, 0.1, 0.3, and 0.5~m. B. Corresponding gait period. Green hatching indicates stable periodic solutions, whereas the remaining regions indicate unstable periodic solutions. Black dashed lines indicate periodic solutions with a walking speed of 1.16~m/s, and purple dashed lines indicate the range analysed in this study. C. Comparison of periodic solutions obtained from representative parameter sets (a--c in A and B) with human walking data. Grey shading indicates the double-support phase. D. Stability with respect to VPP height $\eta$ and touchdown angle $\alpha_0$ for periodic solutions with a walking speed of 1.16~m/s. E, F. Time courses of the posture angle for unstable periodic solutions. E. VPP located below the CoM ($\eta=-0.2$~m; d in A, B, and D). F. VPP exceeding the upper height limit for stabilization ($\eta=0.5$~m; e in A, B, and D). $T$ denotes the step period, which is half the gait period.}\vspace{-18mm}
\label{parameterize}
\end{center}
\end{figure*}

We searched for periodic walking solutions by varying the touchdown angle $\alpha_0$, leg stiffness $k$, and VPP height $\eta$.
Figures~\ref{parameterize}A and B show colour maps of walking speed and gait period, respectively, for the periodic solutions obtained for different combinations of $\alpha_0$ and $k$ at $\eta=-0.2$, 0.1, 0.3, and 0.5~m.
Walking speed was defined as the average speed over one gait cycle, and gait period as the time from touchdown of one leg to the subsequent touchdown of the same leg.
Figure~\ref{parameterize}C compares periodic solutions obtained from representative parameter sets with experimental data from human walking at a walking speed of 1.3~m/s and a gait period of 1~s.

For all values of $\eta$, periodic solutions existed over a broad region of the $\alpha_0$--$k$ parameter space for $\alpha_0<77^\circ$.
Overall, both walking speed and gait period tended to increase as $\alpha_0$ decreased.
At $\eta=0.3$ and 0.5~m, the parameter region in which periodic solutions existed expanded substantially.
Their stability, however, differed markedly with VPP height.
No stable periodic solutions were obtained at $\eta=-0.2$~m, whereas stable periodic solutions appeared in two distinct parameter regions at $\eta=0.1$~m and in three distinct regions at $\eta=0.3$ and 0.5~m.


The elongated stable region around $\alpha_0=70^\circ$ for $\eta\geq0.1$~m contained solutions with a walking speed of approximately 1.2~m/s and a gait period of approximately 1.0~s, together with features resembling human walking, including the vertical motion of the CoM and ground reaction force patterns (Fig.~\ref{parameterize}C, a; $\alpha_0=68^\circ$, $k=13000$~N/m).
By contrast, the rounded stable region at $\alpha_0>72^\circ$, also present for $\eta\geq0.1$~m, contained solutions with a walking speed of approximately 1.0~m/s but a very short gait period and small step length (Fig.~\ref{parameterize}C, b; $\alpha_0=76^\circ$, $k=16000$~N/m).
The stable region at $\alpha_0<66^\circ$ for $\eta=0.3$ and 0.5~m contained solutions with a walking speed of approximately 1.2~m/s but a long gait period, large trunk postural oscillations, and large step length (Fig.~\ref{parameterize}C, c; $\alpha_0=55^\circ$, $k=4200$~N/m).
Thus, among these stable solutions, those around $\alpha_0=70^\circ$ most closely reproduced the characteristics of normal human walking.


The regions in which additional periodic solutions emerged at $\eta=0.3$ and 0.5~m also contained numerous solutions with characteristics distinct from those of human walking.
In the region with small $\alpha_0$ and large $k$, all periodic solutions were unstable, and the vertical ground reaction force exhibited a triple-peaked pattern rather than the double-peaked pattern typically observed during normal human walking (see Supplementary Information S1 for details).
Periodic solutions in the region with very small $k$ were also all unstable and exhibited a four-peaked vertical ground reaction force (see Supplementary Information S1 for details).
In addition, the same parameter region contained numerous other sets of periodic solutions that were not continuously connected to the solution sets described above and exhibited vertical ground reaction forces with three or more peaks (see Supplementary Information S1 for details).


Based on these results, the following analyses were restricted to periodic solutions with $66^\circ<\alpha_0<72^\circ$, which exhibited characteristics similar to those of human walking (see Supplementary Information S2 for solutions outside this range).
We further focused on periodic solutions with a walking speed of 1.16~m/s, corresponding to normal human walking.
For each $\alpha_0$, two periodic solutions with different values of $k$ existed.
We analysed only the periodic solutions with the smaller value of $k$, as stable periodic solutions were found among them.
Figure~\ref{parameterize}D shows the stability of these periodic solutions with respect to VPP height $\eta$ and touchdown angle $\alpha_0$.


For $\eta<0$, all periodic solutions were unstable.
When the VPP was located below the CoM, the ground reaction force acting on the upper body generated a moment that increased postural deviations, destabilizing posture in a manner analogous to an inverted pendulum.
By contrast, stable periodic solutions emerged for $\eta>0$.
When the VPP was located above the CoM, the ground reaction force generated a restoring moment against postural deviations, stabilizing upper-body posture through a roly-poly-like mechanical mechanism.


However, as $\eta$ was increased further, the periodic solutions became unstable again despite the VPP remaining above the CoM.
Although the upper limit of VPP height depended on parameters such as the touchdown angle $\alpha_0$, individual periodic solutions progressively lost stability as VPP height increased, and all periodic solutions analysed were unstable for $\eta>0.6$~m.
These results demonstrate that positioning the VPP above the CoM does not necessarily stabilize posture and that there is an upper limit to the VPP height at which posture can be stabilized (Fig.~\ref{parameterize}D).
Destabilization with increasing VPP height was also observed for periodic solutions exhibiting characteristics different from those of normal human walking (see Supplementary Information S2 for details).


Finally, we compared the characteristics of the instabilities that occurred below the lower and above the upper limits of VPP height.
Figures~\ref{parameterize}E and F show the time courses of the posture angle when the VPP was located below the CoM at $\eta=-0.2$~m ($\alpha_0=69^\circ$, $k=14200$~N/m; d in Fig.~\ref{parameterize}A, B, and D) and when the VPP exceeded the upper height limit for stabilization at $\eta=0.5$~m ($\alpha_0=69^\circ$, $k=12650$~N/m; e in Fig.~\ref{parameterize}A, B, and D).
When the VPP was located below the CoM, the posture angle oscillated with a period approximately equal to the step period (half the gait period), while the centre of oscillation progressively diverged in one direction, eventually resulting in a fall (Fig.~\ref{parameterize}E; see Supplementary Movie S1).
By contrast, when the VPP exceeded the upper limit, the posture angle oscillated with a period approximately twice the step period (i.e., approximately equal to the gait period), while its amplitude progressively increased until the model eventually fell (Fig.~\ref{parameterize}F; see Supplementary Movie S2).
Thus, although posture became unstable both when the VPP was located below the CoM and when it was excessively high, the two cases exhibited clearly distinct modes of divergence.

\newpage
\clearpage

\subsection*{Mechanism underlying postural instability}


Analysis of the TSLIP model with VPP control revealed an upper limit to the VPP height at which posture can be stabilized during walking.
However, the TSLIP model involves interactions between two translational degrees of freedom and one rotational degree of freedom, as well as alternating transitions between single- and double-support phases resulting from successive touchdowns of the two legs.
Thus, the TSLIP model constitutes a complex hybrid dynamical system involving both continuous body dynamics and discrete contact transitions, making it difficult to identify the mechanical mechanism by which increasing VPP height destabilizes posture directly from the full model.
We therefore simplified the model based on the characteristics of its periodic solutions and analysed the mechanism underlying postural instability.

\begin{figure*}[t]
\begin{center}
	\includegraphics[width=160mm]{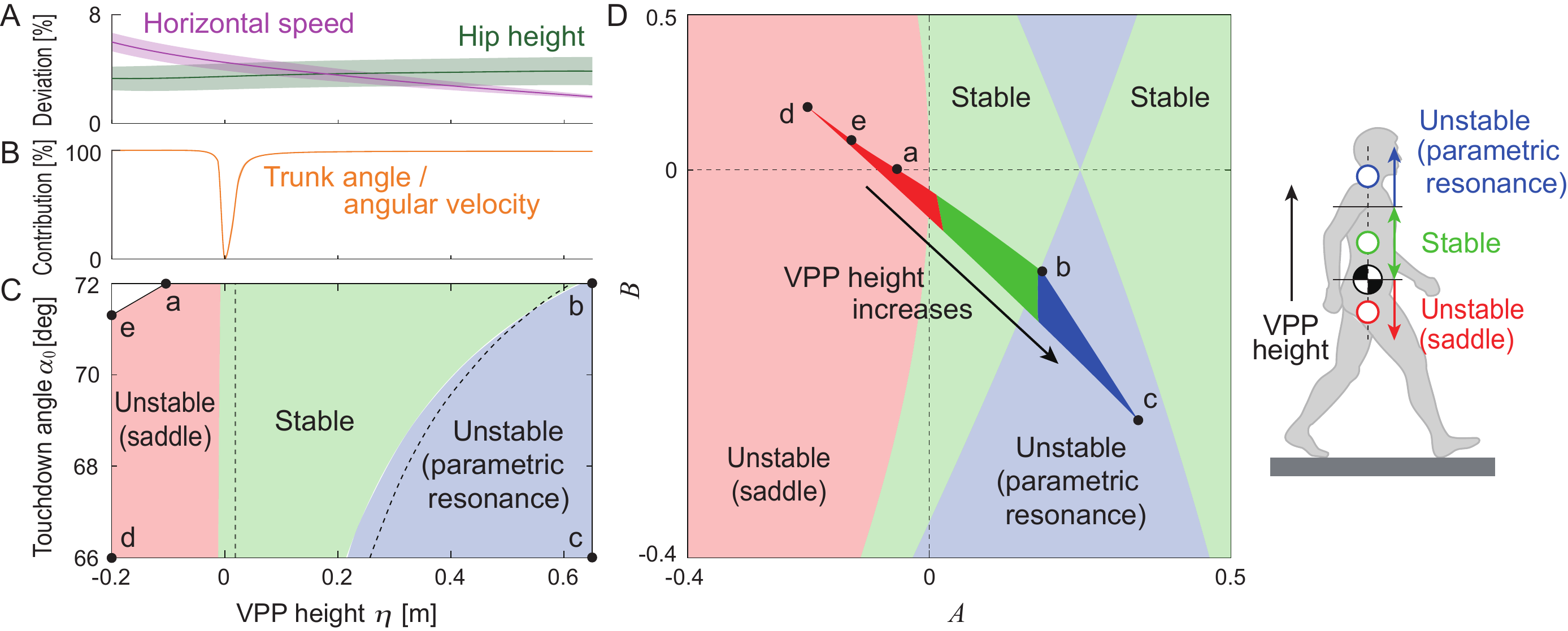}\vspace{-2mm}

\caption{Derivation of the Mathieu equation by simplifying the TSLIP model and analysis of postural stability. A,B. Characteristics of periodic solutions of the TSLIP model as functions of VPP height. A. Maximum deviations in hip height and horizontal speed relative to their respective cycle-averaged values. B. Contribution of the posture angle or its angular velocity to the eigenmode corresponding to the Floquet multiplier with the largest absolute value. Solid lines indicate the mean across all periodic solutions, and shaded bands indicate the standard deviation. In B, the standard deviation is too small to be visible. C,D. Comparison of stability between the reduced Mathieu equation and the TSLIP model. C. Stability with respect to VPP height $\eta$ and touchdown angle $\alpha_0$. Dashed lines indicate the boundaries between stable and unstable regions obtained from the TSLIP model. D. Stability of the TSLIP periodic solutions on the Strutt diagram using the corresponding coefficients $A$ and $B$. Light colours indicate the stable and unstable regions predicted by the Mathieu equation, whereas dark colours indicate the stability of the TSLIP periodic solutions. Points a--e in C correspond to points a--e in D, respectively.}\vspace{-5mm}
\label{Mathieu}
\end{center}
\end{figure*}

First, Fig.~\ref{Mathieu}A shows, for the periodic solutions analysed in Fig.~\ref{parameterize}D, the maximum deviations in hip height and horizontal speed relative to their respective cycle-averaged values as functions of VPP height $\eta$.
Both quantities varied only slightly across the gait cycle, irrespective of $\eta$, indicating that hip height and horizontal speed remained nearly constant during walking.
Figure~\ref{Mathieu}B further shows the contribution of the posture angle or its angular velocity to the eigenmode corresponding to the Floquet multiplier with the largest absolute value for each periodic solution.
Except near $\eta=0$, this eigenmode was dominated by the component associated with either the posture angle or its angular velocity, indicating that the stability of the periodic solutions was governed primarily by the rotational dynamics of the upper body.


Based on these characteristics, we assumed that hip height and horizontal speed remained constant during walking and reduced the governing equations of the TSLIP model to a single rotational degree of freedom described by the upper-body posture angle $\theta$.
We further represented the ground reaction forces exerted by the two legs as a single resultant force $F$ and approximated its temporal variation using a single-harmonic approximation based on its maximum and minimum values.
We also assumed that the posture angle was sufficiently small and that the step length was sufficiently small relative to the hip height.
Under these approximations, the equation governing upper-body posture can be written as $\theta''+(A+B\cos\tau)\theta=f(\tau)$, where $\tau=2\pi t/T$, $t$ is time, $T$ is the step period, and $()'$ denotes differentiation with respect to $\tau$.
Here, $A$ and $B$ are constants determined by walking parameters including the VPP height, and $f(\tau)$ is a $2\pi$-periodic function.
This equation corresponds to a forced Mathieu equation with periodic coefficients.
The stability of this equation is determined by that of the corresponding homogeneous Mathieu equation~\cite{bib_slane1} and can therefore be evaluated from the coefficients $A$ and $B$ using the Strutt diagram.

Figure~\ref{Mathieu}C compares postural stability with respect to VPP height $\eta$ and touchdown angle $\alpha_0$ predicted by the reduced Mathieu equation with that obtained from the TSLIP model (Fig.~\ref{parameterize}D).
Despite the multiple approximations introduced in deriving the Mathieu equation, its stable and unstable regions agreed well with those obtained from the TSLIP model.
This agreement indicates that the postural instability observed in the TSLIP model can be explained by the reduced Mathieu equation.


Figure~\ref{Mathieu}D shows the stability of the TSLIP periodic solutions on the Strutt diagram using the coefficients $A$ and $B$ corresponding to each periodic solution.
The values of $A$ and $B$ varied among the periodic solutions, and points a--e in Fig.~\ref{Mathieu}C corresponded to points a--e in Fig.~\ref{Mathieu}D, respectively.


When the VPP was located below the CoM, the corresponding values of $A$ and $B$ fell within the unstable region on the $A<0$ side of the Strutt diagram (red).
This region corresponds to a saddle-type instability, in which the posture angle oscillates with approximately the same period as the periodic coefficient while the centre of oscillation diverges progressively in one direction.
The divergence observed when the VPP was located below the CoM in Fig.~\ref{parameterize}E can therefore be explained by this instability.


As VPP height increased, the corresponding values of $A$ and $B$ first entered the stable region of the Strutt diagram (green).
With a further increase in VPP height, they entered the unstable region on the $A>0$ side (blue).
In this unstable region, the posture angle oscillates with a period approximately twice that of the periodic coefficient, while its amplitude progressively increases and diverges.
This instability arises from parametric resonance, a characteristic instability of the Mathieu equation.
Thus, the progressive increase and eventual divergence of the posture-angle oscillation observed when the VPP exceeded the upper limit in Fig.~\ref{parameterize}F can be explained by parametric resonance.


These results demonstrate that locating the VPP above the CoM is not sufficient to stabilize upper-body posture during walking.
As VPP height increases, posture is initially stabilized by the restoring effect, but once the VPP exceeds a certain upper limit, the periodic mechanical effects inherent to walking induce parametric resonance and destabilize posture.
Thus, VPP-based postural stabilization has a mechanical upper limit that can be explained by the Mathieu equation.

\newpage
\clearpage

\subsection*{Hypothesis based on the destabilization mechanism and its experimental test}


Our mathematical model showed that there is an upper limit to the VPP height at which posture can be stabilized during walking, beyond which posture becomes unstable through parametric resonance.
How, then, is the VPP observed during human walking related to this mechanical constraint?
To address this question, we formulated a hypothesis based on the destabilization mechanism identified by the mathematical model and tested its predictions using experimental measurements of human walking.

\subsubsection*{Hypothesis}

\begin{figure*}[t!]
\begin{center}
	\includegraphics[width=160mm]{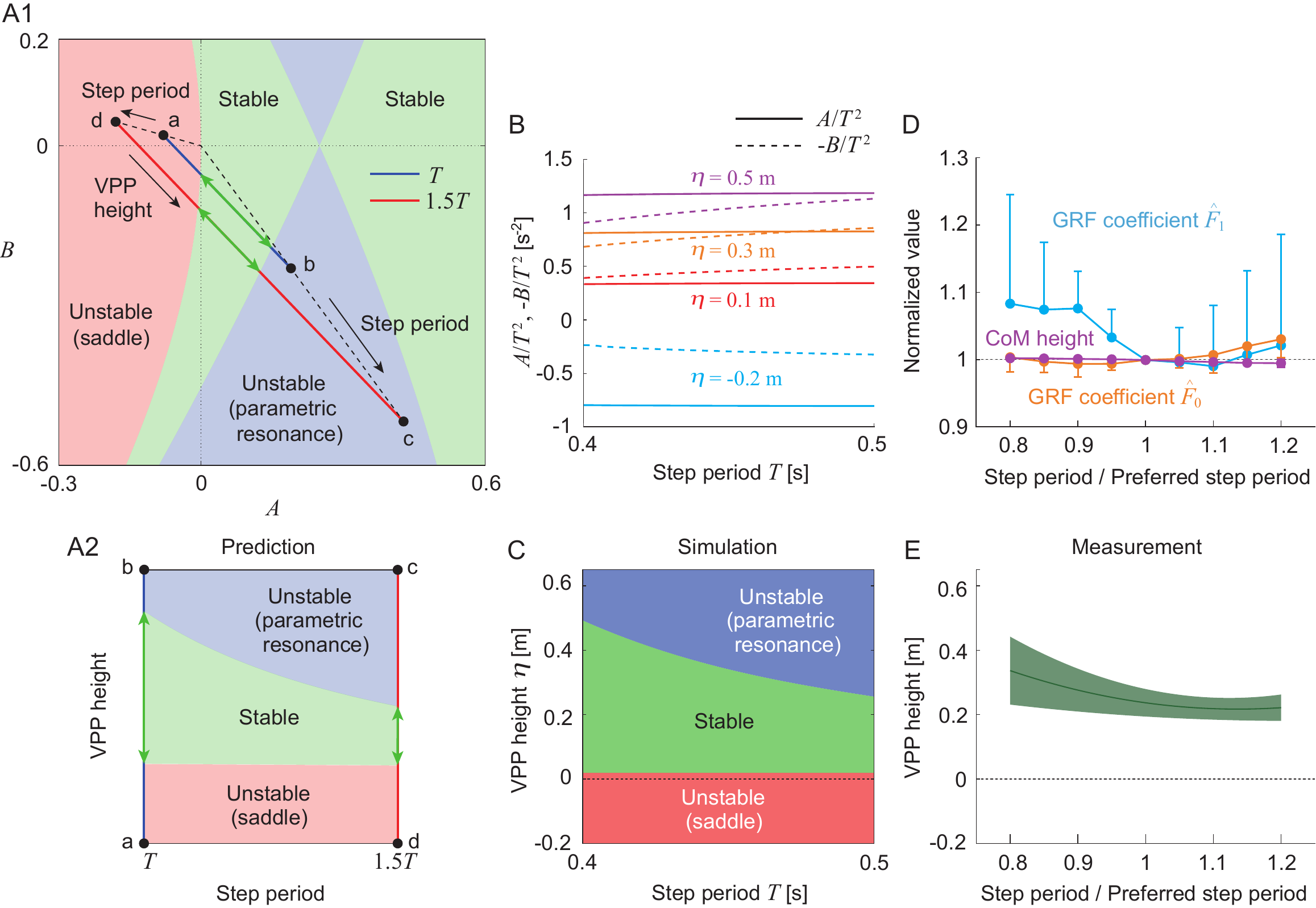}\vspace{-3mm}

\caption{VPP height and stability with changes in step period at a constant walking speed. A. Changes in stability with step period. A1. Explanation based on the Strutt diagram. The line represents solutions corresponding to different VPP heights at a given step period $T$, and its change when only the step period is varied while the other parameters are held constant. A2. Predicted changes in the stable range of VPP heights with step period. The results in A1 are represented in terms of VPP height versus step period, with points a--d in A1 corresponding to points a--d in A2, respectively. B. Changes with step period in $A/T^2$ and $-B/T^2$ as functions of VPP height $\eta$ in the TSLIP model. C. Stability with respect to step period and VPP height in the TSLIP model. D. Changes with step period in CoM height and the coefficients $\hat{F}_0$ and $\hat{F}_1$ of the single-harmonic approximation of the ground reaction force during human walking. Each value is normalized to its value at the preferred step period. Symbols and error bars indicate the mean and standard deviation across participants, respectively. E. VPP height as a function of step period during human walking, estimated using the linear mixed-effects models. The solid line indicates the estimated mean, and the shaded band represents the mean $\pm$ the estimated standard deviation converted back to the original units.}\vspace{-6mm}
\label{period}
\end{center}
\end{figure*}

The two coefficients $A$ and $B$ of the Mathieu equation derived from the reduced TSLIP model are both proportional to the square of the step period $T$ (Eq.~(\ref{mathieu}) in Methods).
We therefore first considered the effect of varying only the step period $T$ while holding the other quantities determining $A$ and $B$ constant.
As illustrated on the Strutt diagram in Fig.~\ref{period}A1, increasing the step period changes $A$ and $B$ and thereby narrows the range of VPP heights over which posture remains stable.
Consequently, the upper limit of VPP height for postural stabilization is predicted to decrease with increasing step period (Fig.~\ref{period}A2).


During actual walking, changing the step period may also alter other mechanical quantities that determine $A$ and $B$.
However, when mean walking speed was held constant, $A/T^2$ and $-B/T^2$ associated with a given VPP height changed only slightly with step period (Fig.~\ref{period}B).
Thus, under constant-speed conditions, the effect proportional to the square of the step period is expected to dominate as the step period increases, leading to a decrease in the upper limit of VPP height, as predicted from the Strutt diagram.


To determine whether this prediction also holds in the original TSLIP model, we examined the stability of the periodic solutions with a mean walking speed of 1.16~m/s analysed in Fig.~\ref{parameterize}D with respect to step period and VPP height $\eta$ (Fig.~\ref{period}C).
Consistent with the prediction from the Mathieu equation, the stable range of VPP heights narrowed as the step period increased, and its upper limit decreased.


Based on these results, we hypothesized that \textit{increasing the step period while maintaining a constant walking speed decreases the upper limit of VPP height for postural stabilization and narrows the stable range of VPP heights}.
If this mechanical constraint is reflected in the range of VPP heights formed during human walking, the distribution of VPP height should shift towards lower values and become narrower as the step period increases.
We therefore predicted that, during human walking, both the mean VPP height and its standard deviation would decrease with increasing step period.
We tested these predictions experimentally.

\subsubsection*{Experimental test}


We analysed treadmill walking data from eleven participants who walked at a fixed belt speed of 1.3~m/s.
We first measured the preferred step period of each participant.
Participants then walked under multiple conditions in which the step period was increased or decreased relative to their preferred step period using a metronome, and the VPP height was calculated for each condition.
By systematically varying the step period while maintaining a constant walking speed, we tested the hypothesis and predictions derived from the mathematical model.


Changing the step period, however, may also alter mechanical quantities other than the step period itself that determine the Mathieu coefficients $A$ and $B$.
We therefore examined the CoM height and the coefficients $\hat{F}_0$ and $\hat{F}_1$ of the single-harmonic approximation of the ground reaction force using the human walking data.
These quantities are closely related to the mechanical quantities determining the Mathieu coefficients $A$ and $B$.
As in the model analysis, $\hat{F}_0$ and $\hat{F}_1$ were calculated from the maximum and minimum values of the ground reaction force.
As in the mathematical model, these quantities changed relatively little across step periods (Fig.~\ref{period}D).
Thus, under the present experimental conditions, the effect proportional to $T^2$ is expected to play a major role in the changes in $A$ and $B$ associated with changes in step period $T$.


We next quantitatively tested the predictions that the mean VPP height and its standard deviation would decrease with increasing step period.
We applied linear mixed-effects models to the data from all participants and examined the effect of step-period condition on the mean VPP height and its normalized standard deviation.
Both the mean VPP height and its normalized standard deviation showed an overall decreasing trend with increasing step period.
In the linear mixed-effects models, the coefficients of the linear terms were significantly negative, whereas those of the quadratic terms were significantly positive (see Supplementary Information S4 for details).
Thus, as the step period increased, the VPP tended to be formed at lower positions with reduced variability.


Figure~\ref{period}E shows the mean and standard deviation of VPP height as functions of step period, as estimated from the linear mixed-effects models, with the standard deviation converted back to the original units (results for individual participants are provided in Supplementary Information S4).
At shorter step periods, the VPP was formed at relatively high positions and exhibited greater variability.
In contrast, at longer step periods, the VPP was generally formed at lower positions and exhibited less variability.
These overall trends were consistent with the prediction of the mathematical model that increasing step period narrows the stable range of VPP heights and lowers its upper limit.


These results suggest that the VPP height formed during human walking may reflect mechanical constraints associated with postural stability.
In particular, the mathematical model predicted that increasing step period lowers the upper limit of VPP height beyond which parametric resonance destabilizes posture, and both VPP height and its variability during human walking showed an overall decreasing trend with increasing step period.
Thus, the VPP may be formed within a range of heights that avoids postural instability due to parametric resonance, thereby contributing to the stabilization of upper-body posture during human walking.

\newpage
\clearpage

\section*{Discussion}


In this study, we focused on the VPP, which has recently attracted attention as a mechanism for postural stabilization during human walking.
VPP-based stabilization can be intuitively understood as a roly-poly-like mechanical mechanism in which a virtual pivot above the CoM generates a restoring effect on upper-body posture.
From this perspective, one might expect posture to remain stable regardless of VPP height, as long as the VPP is located above the CoM.
However, the VPP observed during human walking is confined to a limited range of heights, and the mechanical reason for this constraint has remained unclear.
By analysing a mathematical model incorporating VPP control, we showed that, under reasonable approximations, the governing equation for upper-body posture can be reduced to a Mathieu equation.
We further demonstrated that when the VPP height exceeds a certain upper limit, posture becomes unstable through parametric resonance.
Based on this destabilization mechanism, we predicted that increasing the step period would narrow the stable range of VPP heights and lower its upper limit, and tested this prediction using measurements of human walking.
Both VPP height and its variability showed an overall decreasing trend with increasing step period, consistent with the model-predicted changes in the stable range.
These results suggest that the VPP height observed during human walking may reflect a mechanical constraint associated with the avoidance of postural instability caused by parametric resonance.


Parametric resonance is a phenomenon in which oscillations are amplified by periodic variation of a system parameter and is widely observed in mechanical systems such as swings.
Although the analogy with a roly-poly toy provides an intuitive explanation of VPP-based postural stabilization, it does not account for the intrinsic periodicity of walking.
In actual walking, the ground reaction force varies periodically with the step period, causing the strength of the restoring effect generated by the VPP to vary over time.
Our analysis showed that, under certain conditions, this periodic modulation induces parametric resonance and amplifies postural oscillations from one cycle to the next despite the presence of a restoring effect.
Thus, locating the VPP above the CoM generates a restoring effect on posture, but the periodic modulation of this restoring effect during walking can induce parametric resonance and destabilize posture when VPP height exceeds a certain upper limit.
This finding provides a dynamic mechanical explanation for the upper limit of VPP height that cannot be explained by viewing the VPP simply as a static restoring mechanism.


Reduction to the Mathieu equation not only revealed the mechanical mechanism underlying the upper limit of VPP height but also enabled us to predict how stability changes with walking conditions.
The reduction allowed the relationship between walking parameters and postural stability to be represented geometrically on the Strutt diagram.
In particular, because the Mathieu coefficients $A$ and $B$ are proportional to the square of the step period $T$, changes in the stability boundaries with step period could be predicted directly from the Strutt diagram (Fig.~\ref{period}A).
This geometric relationship led to the testable prediction that the upper limit of VPP height decreases as the step period increases, which could then be related to experimental measurements of human walking.
Thus, model reduction not only facilitated mathematical analysis but also extracted the underlying stability principle from complex walking dynamics and provided a bridge between the mathematical model and human locomotion.


Furthermore, the stability mechanism identified here was not restricted to the human-like periodic solutions that were the primary focus of our analysis.
The TSLIP model used in this study has three major parameters---the touchdown angle $\alpha_0$, leg stiffness $k$, and VPP height $\eta$---and exhibited numerous periodic solutions depending on their combinations (Fig.~\ref{parameterize}A; Supplementary Information S1).
To focus on solutions exhibiting walking speeds, gait periods, body motions, and ground reaction forces similar to those of normal human walking, our main analysis was restricted to $66^\circ<\alpha_0<72^\circ$.
However, stable periodic solutions also existed for $\alpha_0<66^\circ$.
The reappearance of stable periodic solutions in this parameter range could be explained by the corresponding Mathieu coefficients passing through an unstable region associated with parametric resonance and entering another stable region as VPP height increased (see Supplementary Information S2 for details).
The other stable region at $\alpha_0>72^\circ$ also exhibited a stability limit with increasing VPP height, and its destabilization could be explained by a mechanism similar to that identified in the main analysis (see Supplementary Information S2 for details).
Thus, the stability limit with respect to VPP height identified in this study does not appear to be unique to the specific human-like periodic solutions analysed here, but rather represents a more general mechanical property that also emerges in periodic solutions exhibiting different walking patterns.


The VPP has also been reported from the early stages of walking development~\cite{bib_schreff1}.
During early childhood walking, the VPP position is more variable and vertically lower than in older children, and during the earliest stages of walking acquisition the VPP may be located near or even below the CoM.
With development, the variability of VPP position decreases and the VPP becomes more consistently located above the CoM.
These developmental changes are intriguing in light of the relationship between VPP position and postural stability identified in this study.
One possibility is that, during walking development, the VPP changes from being distributed over a broad range that includes positions below the CoM to being formed within a more restricted range above the CoM that permits postural stabilization.
However, this does not imply that the VPP positions observed in young children correspond directly to the unstable regions identified in the present study.
Body dimensions, mass distribution, gait period, and other mechanical properties change substantially during development.
Future studies should therefore incorporate age-dependent body mechanics into the model to determine how the stable range of VPP positions changes during development.
The dependence of postural stability on VPP position demonstrated here may provide a framework for understanding the mechanical basis of such developmental changes in walking.


The mechanical constraint identified in this study may also provide insights into gait changes associated with ageing and disease, beyond its relevance to locomotion in healthy adults.
The VPP has been observed during walking in older adults and individuals with Down syndrome.
These studies reported no substantial difference in the vertical VPP position compared with healthy young adults or control participants, whereas the VPP was located further anteriorly~\cite{bib_firouzi1, bib_vielemeyer2}.
In our model, the VPP was constrained to the body axis connecting the CoM and hip joint, and we focused on its position along this axis, that is, VPP height.
We therefore did not examine the effects of anterior or posterior displacement of the VPP away from the body axis.
Extending the model to allow the VPP to lie outside the body axis would enable investigation of how its fore--aft displacement modifies the limits of postural stability identified here.
Such analyses may help clarify the mechanical relationship between changes in VPP position and postural stability associated with ageing and disease and may ultimately inform principles for the design of rehabilitation strategies and walking-assistance devices.


Moreover, the VPP is not unique to humans but has been observed during bipedal locomotion in various animals, including monkeys~\cite{bib_blickhan1, bib_blickhan2} and birds~\cite{bib_andrada1, bib_blickhan3, bib_drama1, bib_maus1}.
During quadrupedal locomotion in dogs, the lines of action of the ground reaction forces have been reported to intersect near two distinct VPPs, one associated with the forelimbs and the other with the hindlimbs~\cite{bib_andrada2}.
These animals differ substantially from humans in body dimensions, mass distribution, gait period, number of limbs, and other mechanical properties.
Incorporating the body-mechanical characteristics of individual species into the present mathematical framework could therefore reveal how the limits of VPP-based postural stabilization vary with morphology and locomotor mode.
Furthermore, extending the present bipedal model to quadrupedal locomotion may help determine whether VPP-based postural stabilization and its mechanical constraints represent a general principle of locomotion across species and numbers of limbs.


Our results demonstrate that there is a mechanically constrained range of VPP heights within which posture can be stabilized during human walking.
However, the criteria that determine the VPP height actually observed within this stable range remain unclear.
Moreover, the human nervous system may not necessarily control the VPP itself as a direct control target; rather, the VPP may emerge as a mechanical consequence of other motor-control processes~\cite{bib_mohseni1}.
From the perspective of postural stability alone, it might be advantageous for the VPP to be formed sufficiently far from the boundaries of the stable region.
In actual walking, however, VPP height may emerge from multiple mechanical and physiological factors, including the energetic requirements of walking, muscle activity, and joint loading, rather than from postural stability alone.
Indeed, walking-assistance devices incorporating VPP-based control have been reported to reduce muscle activity and improve locomotor energy efficiency~\cite{bib_zhao1}.
Systematically examining the relationships between VPP height and metabolic cost, muscle activity, joint loading, and postural stability may therefore help reveal how the VPP emerges from the interaction between motor control and mechanical and physiological constraints.


This study has several limitations.
First, the TSLIP model used here is a simple two-dimensional abstraction of human walking, representing the body as a rigid trunk supported by spring-like legs.
Although such simple mathematical models are useful for extracting fundamental mechanical principles underlying locomotion~\cite{bib_adachi2, bib_adachi1, bib_geyer1, bib_maus1, bib_okamoto1, bib_srinivasan1}, the present model does not account for the multijoint structure of the human body, the musculoskeletal system, active neural control, or three-dimensional postural control including frontal-plane dynamics.
We have previously developed more detailed neuromusculoskeletal models of locomotion~\cite{bib_aoi1, bib_aoi2, bib_aoi3, bib_arai1, bib_kim1, bib_nishizaki1, bib_tamura1}.
Future studies using these more biologically realistic models should investigate whether VPP-based postural stabilization and its stability limit imposed by parametric resonance also emerge under such conditions.


Second, we constrained the VPP to the body axis and therefore did not consider the fore--aft displacement of the VPP associated with ageing and disease, as discussed above.
Future extensions allowing the VPP to lie outside the body axis will be required to determine how its fore--aft position affects the limits of postural stability.


Third, several simplifications were introduced to derive the Mathieu equation, including assuming constant hip height and horizontal speed, approximating the ground reaction force using a single-harmonic function, and introducing small-angle and step-length approximations.
Although the resulting Mathieu equation reproduced the stability of the original TSLIP model well, the quantitative effects of each approximation on the location of the stability boundaries require further investigation.


Fourth, our human walking experiments showed that the changes in VPP height and its variability with step period were consistent with the model-predicted changes in the stable region, but parametric resonance itself was not directly observed in humans.
The experimental results therefore do not demonstrate that humans actively perceive the instability boundary associated with parametric resonance and regulate the VPP to avoid it.
Future studies combining more detailed perturbation experiments with mathematical models incorporating individual body characteristics will be required to establish a causal relationship between the theoretically predicted stability boundaries and the VPP positions that emerge during actual human walking.

\newpage
\clearpage

\section*{Methods}

\subsection*{Model}


We used the TSLIP model (spring-loaded inverted pendulum model with trunk)~\cite{bib_maus1} (Fig.~\ref{VPPmodel}B).
The model consists of a rigid body moving in a two-dimensional plane and two massless spring legs.
The rigid body represents the trunk, with mass $M$ and moment of inertia $J$ about its centre of mass (CoM).
The horizontal and vertical positions of the CoM are denoted by $x$ and $z$, respectively, with the origin defined at a point on the ground.
The two spring legs represent the left and right legs and are denoted as leg $i$ ($i=1,2$).
The length of leg $i$ is denoted by $L_i$, and its angle from the horizontal by $\alpha_i$.
All angles in the model are defined as positive in the clockwise direction.
Both legs are connected to the trunk at the hip joint, which is located at a distance $r$ from the CoM.
The spring stiffness and natural leg length are denoted by $k$ and $L_0$, respectively.
The line connecting the CoM and the hip joint defines the body axis, and its angle from the vertical is denoted by $\theta$.
The gravitational acceleration is denoted by $g$.
The model parameters were set to $M=80$~kg, $J=5$~kg\,m$^2$, $r=0.1$~m, $L_0=1$~m, and $g=9.8$~m/s$^2$.


During the swing phase, when the foot is off the ground, the leg maintains the touchdown angle $\alpha_0$ and the natural length $L_0$.
When the foot reaches the ground, it makes contact and remains fixed at the contact point while receiving a ground reaction force.
After touchdown, the leg is initially compressed and subsequently extends, and liftoff occurs when the leg returns to its natural length $L_0$.


We incorporated VPP control into this model.
The VPP was constrained to the body axis, and its position was represented by the signed distance $\eta$ from the CoM along this axis.
The CoM was defined as $\eta=0$, with the direction from the hip towards the head along the body axis defined as positive.
Thus, $\eta>0$ indicates that the VPP is located on the head side of the CoM, whereas $\eta<0$ indicates that it is located on the hip side.
Because the hip joint is located a distance $r$ from the CoM towards the hip along the body axis, the signed distance from the hip joint to the VPP along the body axis is $r+\eta$.
To ensure that the ground reaction force exerted through each leg always points towards the VPP, a force component orthogonal to the spring force was added.
The angle from the horizontal of the line connecting the foot of leg $i$ to the VPP is denoted by $\beta_i$.
The equations of motion are then given by
\begin{eqnarray}
M\ddot{x}&\hspace{-2mm}=\hspace{-2mm}&\displaystyle\sum_{i=1}^2F_i^x \nonumber \\
M\ddot{z}&\hspace{-2mm}=\hspace{-2mm}&\displaystyle\sum_{i=1}^2F_i^z-Mg \label{equ_motion} \\
J\ddot{\theta}&\hspace{-2mm}=\hspace{-2mm}&-\displaystyle\sum_{i=1}^2\eta F_i\cos(\beta_i-\theta) \nonumber
\end{eqnarray}
where
\begin{eqnarray}
\left[\begin{array}{c}
F_i^x \\
F_i^z \\
\end{array}\right]&\hspace{-2mm}=\hspace{-2mm}&R_i\left[\begin{array}{c}
-\cos\alpha_i \\
\sin\alpha_i \\
\end{array}\right]+R_i\tan(\beta_i-\alpha_i)\left[\begin{array}{c}
\sin\alpha_i \\
\cos\alpha_i \\
\end{array}\right] \nonumber \\
R_i&\hspace{-2mm}=\hspace{-2mm}&\left\{\begin{array}{cc}
-k(L_i-L_0) & \mbox{Stance} \\
0 & \mbox{Swing} \\
\end{array}\right. \nonumber \\
F_i&\hspace{-2mm}=\hspace{-2mm}&\sqrt{(F_i^x)^2+(F_i^z)^2} \nonumber
\end{eqnarray}

\subsection*{Search for periodic solutions and stability analysis}


The state of the model is described by $[x,z,\theta,\dot{x},\dot{z},\dot{\theta},\alpha_1,\alpha_2]$.
To search for periodic solutions corresponding to walking, we defined a Poincar\'e section at the maximum CoM height, that is, when $\dot{z}=0$ and $\ddot{z}<0$.
Because the equations of motion are invariant under horizontal translations, the absolute horizontal position $x$ can be excluded from the state variables when searching for periodic solutions.
Furthermore, at the instant when the CoM height reaches its maximum, only one leg is in contact with the ground, while the swing-leg angle is fixed at $\alpha_0$ in the present model.
Thus, only the stance-leg angle needs to be considered on the Poincar\'e section.
Denoting the stance-leg angle by $\alpha$, the state on the Poincar\'e section is defined as $\zeta=[z,\theta,\dot{x},\dot{\theta},\alpha]$.


Let $P$ denote the Poincar\'e map and $\zeta_n$ the state at the $n$th crossing of the Poincar\'e section, such that $\zeta_{n+1}=P(\zeta_n)$.
We numerically searched for a fixed point $\zeta^*$ satisfying $\zeta^*-P(\zeta^*)=0$ using the Newton--Raphson method.
Based on human experimental data, we searched for periodic solutions with a CoM height of $z^*=1.075$~m.
The resulting fixed point $\zeta^*$ corresponds to a periodic walking solution.


In the present model, one step is defined as the interval from the single-support phase of one leg at which the CoM height reaches its maximum, through the subsequent double-support phase initiated by touchdown of the contralateral leg, to the single-support phase of the contralateral leg at which the CoM height again reaches its maximum.
This interval constitutes one iteration of the Poincar\'e map.
In normal human walking, one gait cycle consists of two steps, during which the left and right single-support and double-support phases occur alternately.
Therefore, one iteration of the Poincar\'e map in the present model, corresponding to one step, represents half of one gait cycle in normal human walking.


The stability of each periodic solution was evaluated using the Floquet multipliers, defined as the eigenvalues of the Jacobian matrix of the Poincar\'e map linearized around the fixed point $\zeta^*$.
A periodic solution was classified as stable when the absolute values of all Floquet multipliers were less than or equal to 1 and as unstable when the absolute value of at least one Floquet multiplier exceeded 1.
All numerical simulations and stability analyses were performed using MATLAB (R2024a, MathWorks).

\subsection*{Model approximation}


As shown in Fig.~\ref{Mathieu}A, the variations in hip height and horizontal speed during walking were small irrespective of $\eta$.
Furthermore, as shown in Fig.~\ref{Mathieu}B, except near $\eta=0$, the eigenmode corresponding to the Floquet multiplier with the largest absolute value was dominated by the component associated with either the posture angle or its angular velocity.
Based on these characteristics, we assumed that the hip height and horizontal speed remained constant during walking.
We further simplified the model by combining the ground reaction forces exerted through the two legs into a single resultant force $F$ (see Supplementary Information S3 for details).
The equation governing upper-body posture can then be expressed as a one-degree-of-freedom differential equation describing rotational motion about the hip:
\begin{eqnarray}
(J+Mr^2)\ddot{\theta}=-(r+\eta)F\cos(\beta-\theta)+rMg\sin\theta,
\end{eqnarray}
where $\beta$ is the angle of the resultant ground reaction force $F$ from the horizontal.


We further approximated the magnitude of the resultant ground reaction force $F$ using a single-harmonic approximation, $\hat{F}(t)=\hat{F}_0+\hat{F}_1\cos(2\pi t/T)$, where $\hat{F}_0=(F_{\scriptsize{\mbox{max}}}+F_{\scriptsize{\mbox{min}}})/2$ and $\hat{F}_1=-(F_{\scriptsize{\mbox{max}}}-F_{\scriptsize{\mbox{min}}})/2$, with $F_{\scriptsize{\mbox{max}}}$ and $F_{\scriptsize{\mbox{min}}}$ denoting the maximum and minimum values of $F$, respectively.
Assuming that the posture angle is sufficiently small and that the step length is sufficiently small relative to the hip height, we linearized the equation above.
Defining the step period as $T$ and introducing $\tau=2\pi t/T$, the governing equation can be written as follows (see Supplementary Information S3 for details):
\begin{eqnarray}
\theta''+(A+B\cos\tau)\theta=f(\tau) \label{mathieu}
\end{eqnarray}
where $()'$ denotes differentiation with respect to $\tau$.
Defining $\omega=2\pi/T$, denoting the hip height by $z_0$, and denoting the horizontal position of the resultant contact point relative to the hip by $\hat{\xi}(\tau/\omega)$, $A$, $B$, and $f(\tau)$ are given by
\begin{eqnarray}
A&\hspace{-2mm}=\hspace{-2mm}&\displaystyle\frac{T^2}{4\pi^2(J+Mr^2)}\left\{\displaystyle\frac{z_0(r+\eta)}{z_0+r+\eta}\hat{F}_0-rMg\right\} \nonumber \\
B&\hspace{-2mm}=\hspace{-2mm}&\displaystyle\frac{T^2}{4\pi^2(J+Mr^2)}\cdot\displaystyle\frac{z_0(r+\eta)}{z_0+r+\eta}\hat{F}_1 \nonumber \\
f(\tau)&\hspace{-2mm}=\hspace{-2mm}&-\displaystyle\frac{T^2}{4\pi^2(J+Mr^2)}\cdot\displaystyle\frac{(r+\eta)}{z_0+r+\eta}\hat{\xi}\left(\displaystyle\frac{\tau}{\omega}\right)(\hat{F}_0+\hat{F}_1\cos\tau) \nonumber
\end{eqnarray}
The function $f(\tau)$ is $2\pi$-periodic, and Eq.~(\ref{mathieu}) therefore corresponds to a periodically forced Mathieu equation.
For a linear periodic system, the nonhomogeneous term $f(\tau)$ does not itself determine the stability of the system; rather, stability is determined by that of the corresponding homogeneous equation, $\theta''+(A+B\cos\tau)\theta=0$~\cite{bib_slane1}.
Accordingly, the stability of Eq.~(\ref{mathieu}) was determined using the Strutt diagram for the Mathieu coefficients $A$ and $B$.

\subsection*{Human walking measurements and data processing}


Twelve healthy male participants walked on an instrumented treadmill (Bertec, ITR3017) at a belt speed of $1.3$~m/s.
One participant was excluded from the analysis because deviations to an atypical walking pattern in which the ipsilateral upper and lower limbs swung in the same direction, and subsequent corrective movements were observed in multiple trials under a particular step-period condition.
Thus, data from eleven participants (age: $22.7\pm1.1$ years; height: $174.1\pm4.0$~cm; body mass: $64.9\pm8.7$~kg) were included in the final analysis.
The experimental protocol was approved by the Ethics Committee of the Graduate School of Engineering Science, The University of Osaka (approval number: R5-5-7), and the experiments were conducted in accordance with its ethical guidelines.
Written informed consent was obtained from all participants prior to the experiments.


First, walking was measured without a metronome, and the mean step period was defined as the preferred step period for each participant.
Nine step-period conditions were then established relative to the preferred step period (100\%): 80\%, 85\%, 90\%, 95\%, 100\%, 105\%, 110\%, 115\%, and 120\%.
In each condition, metronome beats were presented at timings corresponding to the prescribed step period, and participants were instructed to make foot contact in synchrony with the beats.
Each trial lasted 30~s, and three trials were conducted for each step-period condition.


To measure body motion during walking, 22 optical markers were attached to the body, and their three-dimensional coordinates were recorded at a sampling frequency of 300~Hz using a motion-capture system (Qualisys, Miqus M3 and Oqus 300).
The markers were placed at three locations on the head (Head Top, Head Front, and Head Rear), three locations on each upper limb (Shoulder, Elbow, and Wrist), one location on each side of the waist (Waist), five locations on each lower limb (Hip, Knee, Ankle, Toe, and Heel), and the Offset.
Whole-body CoM position was calculated from the marker coordinates and anthropometric body-segment mass-distribution data~\cite{bib_ae1}.
To examine how the mechanical quantities associated with the Mathieu coefficients $A$ and $B$ varied with step period, we also calculated the CoM height and the coefficients $\hat{F}_0$ and $\hat{F}_1$ of the single-harmonic approximation of the ground reaction force.
As in the model analysis, these coefficients were calculated as $\hat{F}_0=(F_{\scriptsize{\mbox{max}}}+F_{\scriptsize{\mbox{min}}})/2$ and $\hat{F}_1=-(F_{\scriptsize{\mbox{max}}}-F_{\scriptsize{\mbox{min}}})/2$, where $F_{\scriptsize{\mbox{max}}}$ and $F_{\scriptsize{\mbox{min}}}$ denote the maximum and minimum magnitudes of the resultant ground reaction force exerted through both legs, respectively.
For each participant, these quantities were normalized to their respective values at the preferred step period (100\% condition).


The ground reaction force data were low-pass filtered using a second-order Butterworth filter with a cutoff frequency of 25~Hz.
For the VPP analysis, we used data from the right leg in all trials.
For each single-support phase, we calculated the VPP position and the coefficient $R^2$, which quantifies the degree of intersection of the ground reaction force lines of action~\cite{bib_vielemeyer1}.
VPP height was defined as the vertical position of the VPP relative to the whole-body CoM.
Based on a previous study~\cite{bib_firouzi1}, only VPPs satisfying $R^2\geq0.8$ were included in the analysis.
Of the 7588 steps obtained across all participants and conditions, 7530 steps (99.2\%) satisfied this criterion.

\subsection*{Statistical analysis}


Based on the hypothesis derived from the mathematical model, we statistically examined whether the mean VPP height and its variability decreased with increasing step period.


First, we defined the step-period ratio as $R_j=T_{ij}/T_{\scriptsize{\mbox{pref}}, i}$, where $T_{ij}$ denotes the prescribed step period of participant $i$ under condition $j$, and $T_{\scriptsize{\mbox{pref}}, i}$ denotes the preferred step period of participant $i$.
For each participant, we calculated the mean VPP height for each step-period condition.
We then applied a linear mixed-effects model to these mean VPP heights, using the centred variable $X_j=R_j-1$ as a predictor, with fixed effects and participant-specific random effects.
To account for a potentially nonlinear relationship between step period and VPP height, the model included terms up to the second order in $X_j$:
\begin{eqnarray}
\eta_{ij}=(\Gamma_0+\gamma_{i0})+(\Gamma_1+\gamma_{i1})X_j+(\Gamma_2+\gamma_{i2})X_j^2+\epsilon_{ij} \label{LMM}
\end{eqnarray}
where $\eta_{ij}$ denotes the mean VPP height of participant $i$ under step-period condition $j$; $X_j$ denotes the step-period ratio centred at the preferred step period (100\% condition, $R_j=1$); $\Gamma_{0,1,2}$ are the fixed-effect coefficients; $\gamma_{i0,i1,i2}$ are the participant-specific random-effect coefficients; and $\epsilon_{ij}$ is the residual error.
We assumed an unstructured covariance matrix for the random effects, allowing the variances of the random-effect coefficients and the covariances between them to be estimated freely.


Inspection of the residuals from an initial model assuming homoscedasticity revealed a tendency for greater residual variability at shorter step periods.
To capture the dependence of the residual standard deviation on step period using a small number of parameters while ensuring its positivity, we adopted an exponential variance structure given by
\begin{eqnarray}
\epsilon_{ij}\sim\mathcal{N}(0,s_j^2), \qquad s_j=s_0\exp(\delta X_j)
\end{eqnarray}
where $s_0$ is the residual standard deviation at the preferred step period ($X_j=0$), and $\delta$ is a coefficient characterizing the dependence of the residual standard deviation on step period.
We estimated these parameters and the fixed-effect coefficients from the experimental data to evaluate the relationship between step period and VPP height.


We next examined the effect of step period on the variability of VPP height.
For each participant, the standard deviation of VPP height was calculated for each step-period condition and normalized by the standard deviation in the 100\% condition.
The 100\% condition was used only as the reference for normalization and was excluded from the statistical analysis of the normalized standard deviation.
As in the analysis of VPP height, we applied a linear mixed-effects model to the resulting normalized standard deviations, using the centred step-period ratio $X_j$ as a predictor, with fixed effects and participant-specific random effects.
To account for a potentially nonlinear relationship between step period and the variability of VPP height, the model included terms up to the second order in $X_j$:
\begin{eqnarray}
\sigma_{ij}=(\Lambda_0+\lambda_{i0})+(\Lambda_1+\lambda_{i1})X_j+(\Lambda_2+\lambda_{i2})X_j^2+\varepsilon_{ij}
\end{eqnarray}
where $\sigma_{ij}$ denotes the normalized standard deviation of VPP height of participant $i$ under step-period condition $j$; $\Lambda_{0,1,2}$ are the fixed-effect coefficients; $\lambda_{i0,i1,i2}$ are the participant-specific random-effect coefficients; and $\varepsilon_{ij}$ is the residual error.
As in the analysis of VPP height, we assumed an unstructured covariance matrix for the random effects, allowing the variances of the random-effect coefficients and the covariances between them to be estimated freely.


For the residual errors, however, we assumed a normal distribution with a common variance across all step-period conditions included in the analysis,
\begin{eqnarray*}
\varepsilon_{ij}\sim\mathcal{N}(0,s_{\sigma}^2)
\end{eqnarray*}
where $s_{\sigma}$ is the residual standard deviation, which was assumed to be independent of step-period condition.
The fixed-effect coefficients were estimated from the experimental data to evaluate the relationship between step period and the variability of VPP height.


All statistical analyses were performed using R (version 4.6.1) with the nlme package (version 3.1-171).
Both linear mixed-effects models were fitted using restricted maximum likelihood (REML).
The statistical significance of each fixed-effect coefficient was assessed using a two-sided Wald-type $t$-test.
The significance level was set at 0.05.


For visualization in Fig.~\ref{period}E, the regression curve for the normalized standard deviation obtained from the fixed-effect coefficients was converted back to the original units by multiplying it by the mean across participants of their VPP height standard deviations in the 100\% condition.

\newpage
\clearpage

\section*{Acknowledgements}

This study was supported in part by JSPS KAKENHI Grant Numbers JP26H00477, JP24H00297, and JP20H00229, and JST FOREST Program Grant Number JPMJFR2021.

\section*{Data availability}

The data will be made available upon acceptance of the manuscript.

\section*{Code availability}

The code used for the numerical simulations and stability analyses will be made available upon acceptance of the manuscript.

\section*{Competing interests}

The authors declare no competing interests.

\section*{Author contributions}


SA conceived and designed the study.
RI, MA, SO, and YT performed the computer simulations of the mathematical models.
SO and NT conducted the human walking experiments and collected the experimental data.
RI, MA, SO, and YT analysed the data in consultation with NT, YA, and SA.
RI, MA, SO, and SA wrote the manuscript.
All authors reviewed and approved the manuscript.

\newpage
\clearpage





\newpage
\clearpage
\resetlinenumber
\section*{Supplementary Information}

\setcounter{page}{1}
\renewcommand{\figurename}{Figure S$\!\!$}
\renewcommand{\tablename}{Table S$\!\!$}
\renewcommand{\theequation}{S\arabic{equation}}
\setcounter{figure}{0}
\setcounter{equation}{0}
\setcounter{table}{0}

\subsection*{S1. Detailed periodic solutions of the TSLIP model}

\begin{figure*}[!t]
\begin{center}
\vspace{-5mm}
	\includegraphics[width=160mm]{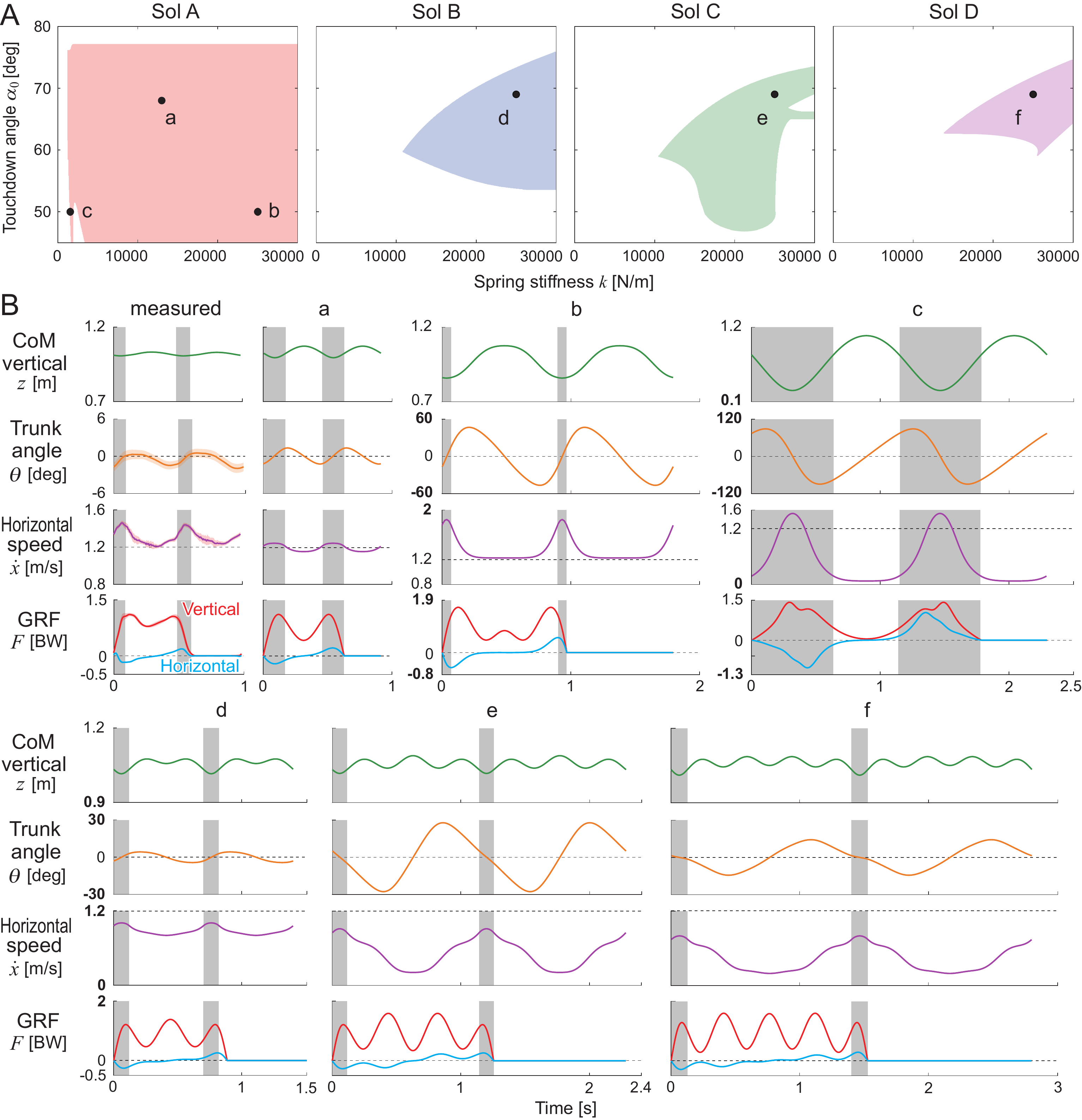}\vspace{-4mm}

\caption{Four sets of periodic solutions (Sol~A--D) obtained with respect to touchdown angle $\alpha_0$ and spring stiffness $k$ at a VPP height of $\eta=0.3$~m. A. Regions in the $\alpha_0$--$k$ parameter space in which each solution set exists. Sol~A corresponds to the periodic solutions analysed in Fig.~\ref{parameterize}. B. Comparison between periodic solutions obtained from the representative parameter sets a--f indicated in A and experimental data from human walking. Solution a is identical to the periodic solution shown in Fig.~\ref{parameterize}. Grey shading indicates the double-support phases.}\vspace{-6mm}
\label{solutions}
\end{center}
\end{figure*}

Using the TSLIP model (Fig.~\ref{VPPmodel}B), we searched for periodic solutions corresponding to walking by varying the touchdown angle $\alpha_0$ and spring stiffness $k$, while fixing the VPP height at $\eta=0.3$~m.
This search identified four qualitatively distinct sets of periodic solutions (Sol~A--D).
Among them, Sol~A corresponds to the periodic solutions analysed in Fig.~\ref{parameterize}.
Figure~S\ref{solutions}A shows the regions in the $\alpha_0$--$k$ parameter space in which each solution set exists.
Figure~S\ref{solutions}B compares periodic solutions obtained from representative parameter sets selected from each solution set with experimental data from human walking (walking speed, 1.3~m/s; gait period, 1~s).
Here, solution a is identical to the periodic solution shown in Fig.~\ref{parameterize}.
Each solution set occupies a distinct region of the parameter space, within which the periodic solutions vary continuously with changes in the parameters.
Although the parameter regions of different solution sets may overlap, the corresponding periodic solutions are separated from one another in state space and therefore exist as distinct periodic solutions.

Among the four solution sets, Sol~A occupied the largest region of the parameter space and included periodic solutions exhibiting characteristics similar to those of human walking.
A representative example is shown in Fig.~S\ref{solutions}B, a ($\alpha_0=68^\circ$, $k=13000$~N/m).


In contrast, as shown in Fig.~\ref{parameterize}A, at $\eta=0.3$ and 0.5~m, the parameter region in which Sol~A existed expanded substantially towards smaller $\alpha_0$ and larger $k$.
In this region, the vertical ground reaction force exhibited a three-peaked profile that differed from that observed during human walking (Fig.~S\ref{solutions}B, b; $\alpha_0=50^\circ$, $k=25000$~N/m).
In the region with small $\alpha_0$ and $k$, the vertical ground reaction force exhibited a four-peaked profile (Fig.~S\ref{solutions}B, c; $\alpha_0=50^\circ$, $k=1500$~N/m).


Comparing the solution sets from Sol~A to Sol~D, the regions of parameter space in which they existed became progressively narrower and tended to be distributed towards larger values of $k$.
The vertical ground reaction force exhibited a characteristic multi-peaked profile for each solution set: a three-peaked profile for Sol~B (Fig.~S\ref{solutions}B, d; $\alpha_0=69^\circ$, $k=25000$~N/m), a four-peaked profile for Sol~C (Fig.~S\ref{solutions}B, e; $\alpha_0=69^\circ$, $k=25000$~N/m), and a five-peaked profile for Sol~D (Fig.~S\ref{solutions}B, f; $\alpha_0=69^\circ$, $k=25000$~N/m).
Periodic solutions with up to nine peaks in the vertical ground reaction force were also identified, although they are not shown in the figure.
As the number of ground reaction force peaks increased, the gait period and fluctuations in posture angle tended to increase, whereas walking speed tended to decrease.

\newpage
\clearpage

\subsection*{S2. Stability structure of periodic solutions exhibiting characteristics different from normal human walking}


In this study, we restricted the main analysis to the range $66^\circ<\alpha_0<72^\circ$ to focus on periodic solutions exhibiting characteristics similar to those of normal human walking.
As shown in Figs.~\ref{parameterize} and S\ref{solutions}, periodic solutions also existed outside this range, at $\alpha_0<66^\circ$ and $\alpha_0>72^\circ$.
Although these solutions exhibited characteristics different from those of normal human walking, stable periodic solutions were also obtained in these parameter ranges.
Here, we show that the stability structure of these periodic solutions can also be explained by the Mathieu equation, as in the case of the periodic solutions examined in the main text.

\begin{figure*}[!t]
\begin{center}
	\includegraphics[width=140mm]{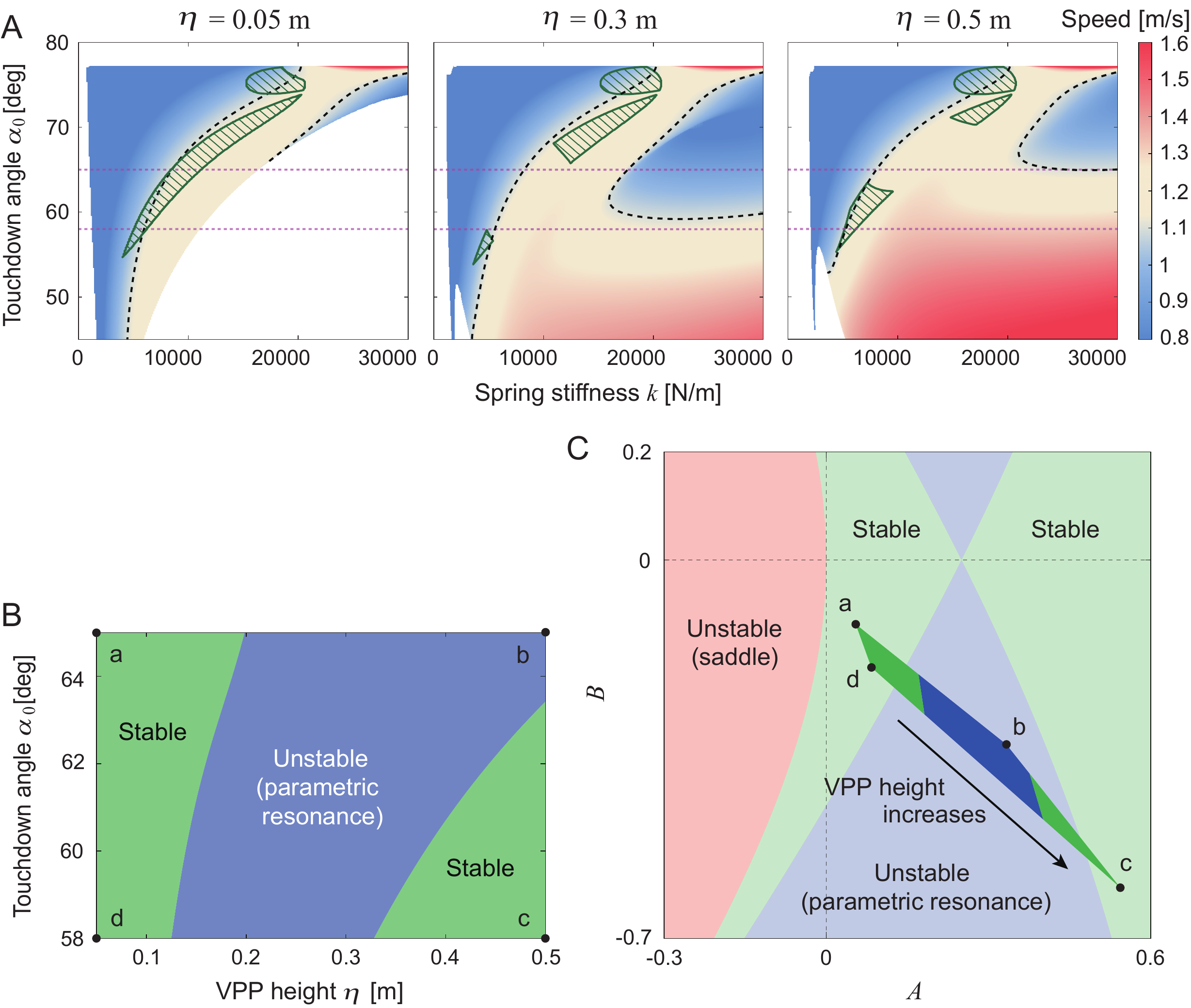}\vspace{-2mm}

\caption{Stability structure of the TSLIP model at small touchdown angles $\alpha_0$. A. Periodic solutions as functions of the touchdown angle $\alpha_0$ and spring stiffness $k$ at $\eta=0.05$, 0.3, and 0.5~m. The colour maps indicate walking speed. The green hatched regions indicate stable periodic solutions, whereas the remaining periodic solutions are unstable. The black dotted lines indicate periodic solutions with a walking speed of 1.1~m/s, and the purple dotted lines indicate the range of touchdown angles examined. B. Stability of periodic solutions with a walking speed of 1.1~m/s as functions of VPP height $\eta$ and touchdown angle $\alpha_0$. C. Representation of the periodic solutions shown in B on the Strutt diagram. The light-coloured regions indicate the stable and unstable regions of the Mathieu equation, whereas the dark-coloured regions indicate the stable and unstable regions obtained from the TSLIP model. Points a--d in B correspond to points a--d in C, respectively.}\vspace{-0mm}
\label{others1}
\end{center}
\end{figure*}

We first focused on stable periodic solutions at $\alpha_0<66^\circ$.
Figure~S\ref{others1}A shows colour maps of the walking speed of the periodic solutions obtained for different combinations of the touchdown angle $\alpha_0$ and spring stiffness $k$ at $\eta=0.05$, 0.3, and 0.5~m.
At $\eta=0.05$~m, two stable regions existed: an elongated stable region and a small rounded stable region.
At $\eta=0.3$ and 0.5~m, an unstable region appeared in the middle of the elongated stable region, dividing it into two separate stable regions.
To understand this change in the stability structure, we performed an analysis similar to that presented in the main text.
Specifically, we restricted the analysis to the range $58^\circ<\alpha_0<65^\circ$ and focused on periodic solutions with a walking speed of 1.1~m/s.
For some values of $\alpha_0$, two periodic solutions with different values of $k$ existed.
In such cases, we analysed only the periodic solutions with the smaller value of $k$, as stable periodic solutions were found among them.

Figure~S\ref{others1}B shows the stability of these periodic solutions as functions of VPP height $\eta$ and touchdown angle $\alpha_0$.
At $\eta=0.05$~m, all periodic solutions examined were stable.
However, as $\eta$ increased, unstable periodic solutions appeared, and at $\eta=0.2$~m, all periodic solutions examined were unstable.
Thus, as in the results presented in the main text, stability was lost with increasing VPP height, indicating the existence of an upper limit to the stable region.
However, when the VPP height was increased further beyond this upper limit, stable periodic solutions reappeared at approximately $\eta=0.32$~m.


As in Fig.~\ref{Mathieu}D, we represented these periodic solutions on the Strutt diagram in terms of the Mathieu coefficients $A$ and $B$ (Fig.~S\ref{others1}C).
Points a--d in Fig.~S\ref{others1}B correspond to points a--d in Fig.~S\ref{others1}C, respectively.
As the VPP height increased, the periodic solutions moved from a stable region of the Mathieu equation into an unstable region associated with parametric resonance and subsequently passed through this unstable region into an adjacent stable region.
Thus, the reappearance of stable periodic solutions with increasing VPP height at $\alpha_0<66^\circ$ can be explained by the transition through an unstable region associated with parametric resonance into another stable region of the Mathieu equation.

\begin{figure*}[!t]
\begin{center}
	\includegraphics[width=140mm]{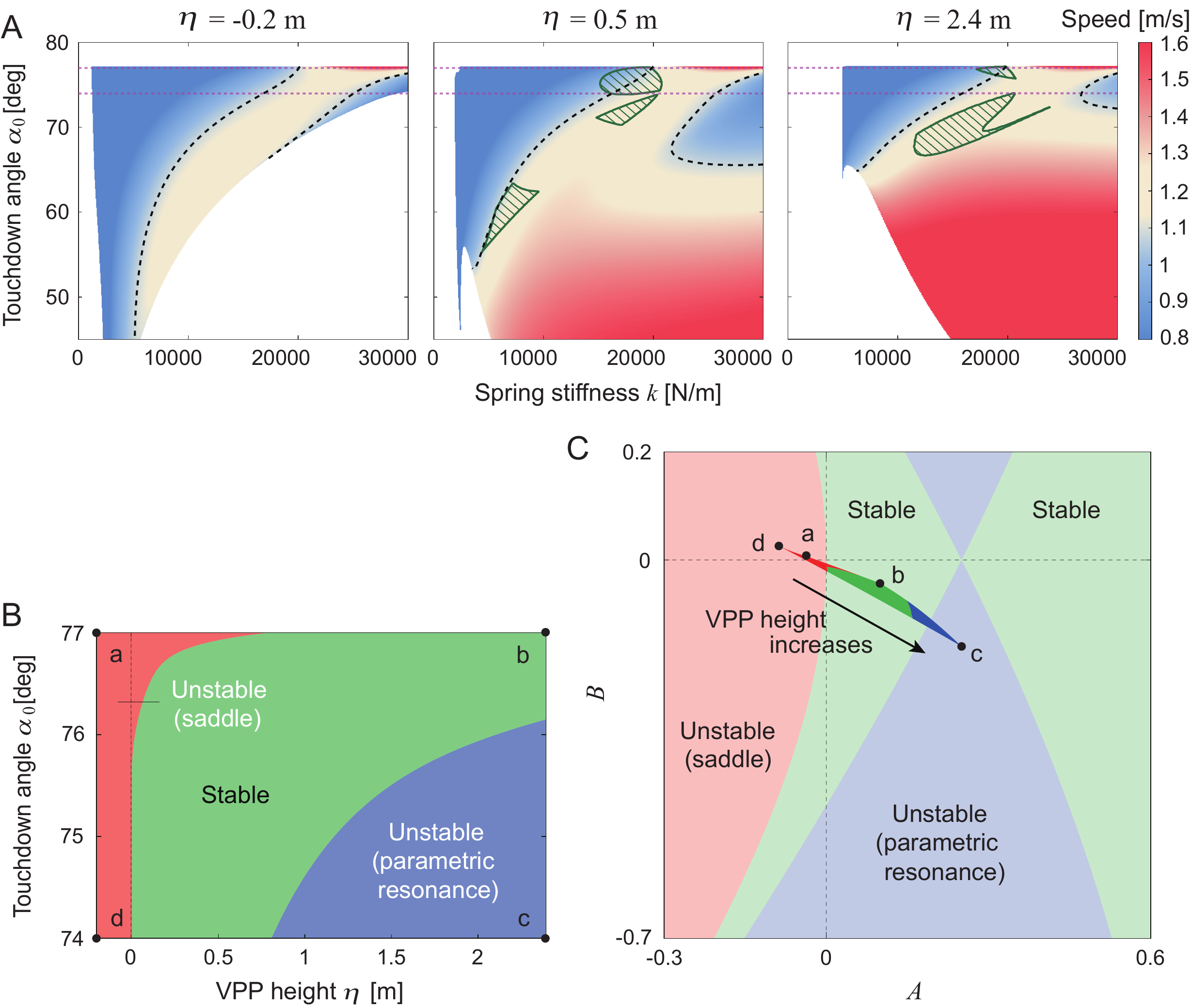}\vspace{-2mm}

\caption{Stability structure of the TSLIP model at large touchdown angles $\alpha_0$. A. Periodic solutions as functions of the touchdown angle $\alpha_0$ and spring stiffness $k$ at $\eta=-0.2$, 0.5, and 2.4~m. The colour maps indicate walking speed. The green hatched regions indicate stable periodic solutions, whereas the remaining periodic solutions are unstable. The black dotted lines indicate periodic solutions with a walking speed of 1.08~m/s, and the purple dotted lines indicate the range of touchdown angles examined. B. Stability of periodic solutions with a walking speed of 1.08~m/s as functions of VPP height $\eta$ and touchdown angle $\alpha_0$. C. Representation of the periodic solutions shown in B on the Strutt diagram. The light-coloured regions indicate the stable and unstable regions of the Mathieu equation, whereas the dark-coloured regions indicate the stable and unstable regions obtained from the TSLIP model. Points a--d in B correspond to points a--d in C, respectively.}\vspace{-0mm}
\label{others2}
\end{center}
\end{figure*}

We next focused on stable periodic solutions at $\alpha_0>72^\circ$.
Figure~S\ref{others2}A shows colour maps of the walking speed of the periodic solutions obtained for different combinations of the touchdown angle $\alpha_0$ and spring stiffness $k$ at $\eta=-0.2$, 0.5, and 2.4~m.
At $\eta=-0.2$~m, no stable periodic solutions were found within the parameter range shown.
At $\eta=0.5$~m, a small rounded stable region existed at large values of $\alpha_0$, and this stable region became smaller at $\eta=2.4$~m.
To understand this change in the stability structure, we similarly restricted the analysis to the range $74^\circ<\alpha_0<77^\circ$ and focused on periodic solutions with a walking speed of 1.08~m/s.
Of the two periodic solutions with different values of $k$ for each $\alpha_0$, we analysed only those with the smaller value of $k$, as stable periodic solutions were found among them.

Figure~S\ref{others2}B shows the stability of these periodic solutions as functions of VPP height $\eta$ and touchdown angle $\alpha_0$.
As in the results presented in the main text, all periodic solutions examined were unstable at $\eta<0$, and stable periodic solutions appeared at $\eta>0$ as $\eta$ increased.
As $\eta$ increased further, unstable periodic solutions reappeared at approximately $\eta=0.8$~m, and the stable region became smaller.


Figure~S\ref{others2}C shows these periodic solutions represented on the Strutt diagram in terms of the Mathieu coefficients $A$ and $B$.
Points a--d in Fig.~S\ref{others2}B correspond to points a--d in Fig.~S\ref{others2}C, respectively.
As the VPP height increased, the periodic solutions moved from an unstable region of the Mathieu equation associated with saddle-type instability into a stable region and subsequently into an unstable region associated with parametric resonance.
Thus, the stable region observed at $\alpha_0>72^\circ$ also has an upper limit of VPP height imposed by parametric resonance, as in the stable region examined in the main text.


These results demonstrate that the stability structure of periodic solutions exhibiting characteristics different from those of normal human walking can also be explained by the stable and unstable regions of the Mathieu equation.
In particular, both the loss of stability through parametric resonance with increasing VPP height and the recovery of stability with a further increase in VPP height can be understood within a unified framework based on the stability structure of the Mathieu equation.

\newpage
\clearpage

\subsection*{S3. Model reduction}

\begin{figure*}[t!]
\begin{center}
\vspace{-0mm}
	\includegraphics[width=120mm]{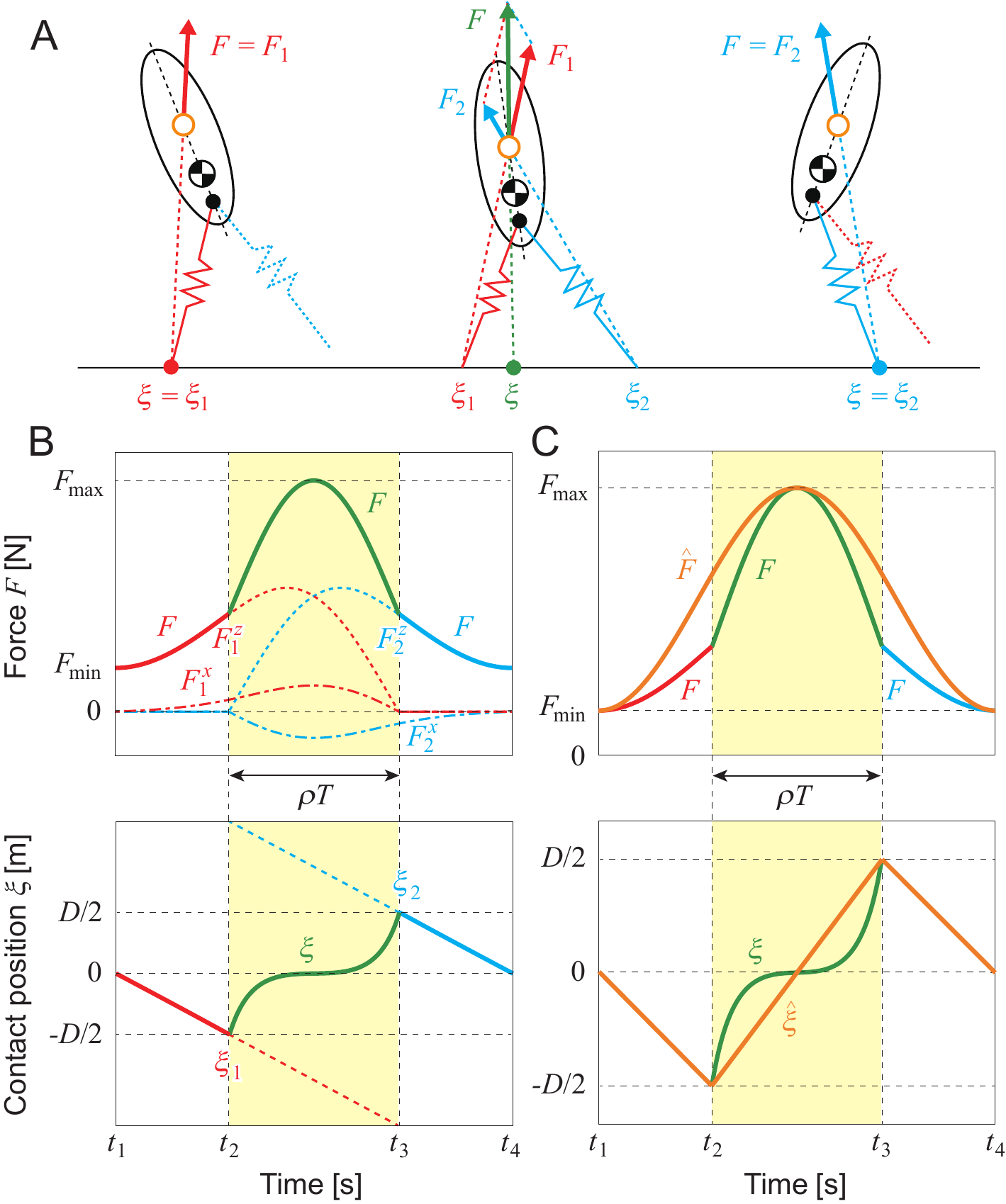}\vspace{-3mm}

\caption{Model reduction. A. Schematic of the ground reaction forces acting on the TSLIP model. B. Combination of the two ground reaction forces during the double-support phase. C. Approximation of the resultant ground reaction force $F$ and contact position $\xi$. Yellow shading indicates the double-support phases.}\vspace{-5mm}
\label{reduction}
\end{center}
\end{figure*}

In the TSLIP model, the ground reaction force is exerted through one leg during the single-support phase and through both legs during the double-support phase, with each ground reaction force vector directed towards the VPP (Fig.~S\ref{reduction}A).
Let $\xi_i$ denote the contact position of leg $i$.
Because the two ground reaction force vectors acting during the double-support phase are both directed towards the same VPP, their vector sum is also directed towards the VPP.
Thus, the two ground reaction forces during the double-support phase can be represented by a single resultant ground reaction force directed from an equivalent contact point towards the VPP.
Denoting the magnitude of this resultant force by $F$ and the horizontal position of its contact point relative to the hip by $\xi$, these quantities are given by (Fig.~S\ref{reduction}B)
\begin{eqnarray}
F&\hspace{-2mm}=\hspace{-2mm}&\sqrt{\left(\displaystyle\sum_{i=1}^2F^x_i\right)^2+\left(\displaystyle\sum_{i=1}^2F^z_i\right)^2} \nonumber \\
\xi&\hspace{-2mm}=\hspace{-2mm}&(r+\eta)\sin\theta-\{z_{\scriptsize{\mbox{h}}}+(r+\eta)\cos\theta\}\displaystyle\frac{\displaystyle\sum_{i=1}^2F^x_i}{\displaystyle\sum_{i=1}^2F^z_i}
\end{eqnarray}
Here, $z_{\scriptsize{\mbox{h}}}$ denotes the instantaneous hip height, and $r+\eta$ is the signed distance from the hip to the VPP along the body axis.
During the single-support phase, when only leg $i$ is in contact with the ground, $F=F_i$ and $\xi=\xi_i$.

Next, as shown in Fig.~\ref{Mathieu}, the variations in hip height and horizontal speed during walking were small for the periodic solutions.
We therefore assumed that these quantities remained constant.
The hip position $(x_{\scriptsize{\mbox{h}}},z_{\scriptsize{\mbox{h}}})$ in the TSLIP model is given by
\begin{eqnarray}
x_{\scriptsize{\mbox{h}}}&\hspace{-2mm}=\hspace{-2mm}&x-r\sin\theta \nonumber \\
z_{\scriptsize{\mbox{h}}}&\hspace{-2mm}=\hspace{-2mm}&z-r\cos\theta
\end{eqnarray}
We denoted the mean hip height and horizontal speed of the periodic solution by $z_0$ and $v_0$, respectively, and imposed the constraints $z_{\scriptsize{\mbox{h}}}=z_0$ and $\dot{x}_{\scriptsize{\mbox{h}}}=v_0$.
Using these constraints together with the resultant ground reaction force $F$ defined above, the equations of motion in Eq.~(\ref{equ_motion}) can be reduced to a one-degree-of-freedom equation describing rotational motion about the hip:
\begin{eqnarray}
(J+Mr^2)\ddot{\theta}=-(r+\eta)F\cos(\beta-\theta)+rMg\sin\theta \label{reduced_eq}
\end{eqnarray}
where $\beta$ is the angle of the resultant ground reaction force from the horizontal.


Based on the temporal profiles of the periodic solutions, we further approximated the magnitude of the resultant ground reaction force $F$ by a single-harmonic function $\hat{F}(t)$ with step period $T$, and the horizontal contact position $\xi$ by a piecewise-linear function $\hat{\xi}(t)$ (Fig.~S\ref{reduction}C).
The two approximations are given by
\begin{eqnarray}
\hat{F}(t)&\hspace{-2mm}=\hspace{-2mm}&\displaystyle\frac{F_{\scriptsize{\mbox{max}}}+F_{\scriptsize{\mbox{min}}}}{2}-\displaystyle\frac{F_{\scriptsize{\mbox{max}}}-F_{\scriptsize{\mbox{min}}}}{2}\cos\displaystyle\frac{2\pi t}{T}\equiv\hat{F}_0+\hat{F}_1\cos\displaystyle\frac{2\pi t}{T} \nonumber \\
\hat{\xi}(t)&\hspace{-2mm}=\hspace{-2mm}&\left\{\begin{array}{lc}
-\displaystyle\frac{D}{(1-\rho)T}(t-t_1) & t_1\le t<t_2 \\
-\displaystyle\frac{D}{2}+\displaystyle\frac{D}{\rho T}(t-t_2) & t_2\le t<t_3 \\
\displaystyle\frac{D}{2}-\displaystyle\frac{D}{(1-\rho)T}(t-t_3) & t_3\le t<t_4 \\
\end{array}\right. \nonumber \\
t_1&\hspace{-2mm}=\hspace{-2mm}&(n-1)T,\ t_2=t_1+\displaystyle\frac{1-\rho}{2}T,\ t_3=t_2+\rho T,\ t_4=nT
\end{eqnarray}
Here, $n$ is an integer indexing the steps, $F_{\scriptsize{\mbox{min}}}$ and $F_{\scriptsize{\mbox{max}}}$ are the minimum and maximum values of $F$, respectively, $D$ is the step length, defined as the horizontal distance between the two feet at touchdown, and $\rho$ is the fraction of the step period $T$ occupied by the double-support phase.
For simplicity, the amplitude of the horizontal contact position relative to the hip was approximated as $D/2$.
Thus, both $\hat{F}(t)$ and $\hat{\xi}(t)$ are periodic functions with period $T$.


Finally, assuming that the posture angle is sufficiently small ($|\theta|\ll1$) and that the step length is sufficiently small relative to the hip height ($D/z_0\ll1$), we linearized Eq.~(\ref{reduced_eq}).
Introducing the dimensionless time $\tau=2\pi t/T$, the equation of motion can be written as
\begin{eqnarray}
\theta''+(A+B\cos\tau)\theta=f(\tau)
\end{eqnarray}
where $()'$ denotes differentiation with respect to $\tau$.
Defining $\omega=2\pi/T$, the coefficients $A$ and $B$ and the function $f(\tau)$ are given by
\begin{eqnarray}
A&\hspace{-2mm}=\hspace{-2mm}&\displaystyle\frac{T^2}{4\pi^2(J+Mr^2)}\left\{\displaystyle\frac{z_0(r+\eta)}{z_0+r+\eta}\hat{F}_0-rMg\right\} \nonumber \\
B&\hspace{-2mm}=\hspace{-2mm}&\displaystyle\frac{T^2}{4\pi^2(J+Mr^2)}\cdot\displaystyle\frac{z_0(r+\eta)}{z_0+r+\eta}\hat{F}_1 \nonumber \\
f(\tau)&\hspace{-2mm}=\hspace{-2mm}&-\displaystyle\frac{T^2}{4\pi^2(J+Mr^2)}\cdot\displaystyle\frac{(r+\eta)}{z_0+r+\eta}\hat{\xi}\left(\displaystyle\frac{\tau}{\omega}\right)\hat{F}\left(\displaystyle\frac{\tau}{\omega}\right) \nonumber
\end{eqnarray}
Because both $\hat{F}(t)$ and $\hat{\xi}(t)$ are periodic functions with period $T$, $f(\tau)$ is a $2\pi$-periodic function.
Thus, under these approximations, the equation of motion is expressed as a periodically forced Mathieu equation.

\newpage
\clearpage

\subsection*{S4. VPP data for all participants and statistical results}

\begin{figure*}[!htbp]
\begin{center}
	\includegraphics[width=160mm]{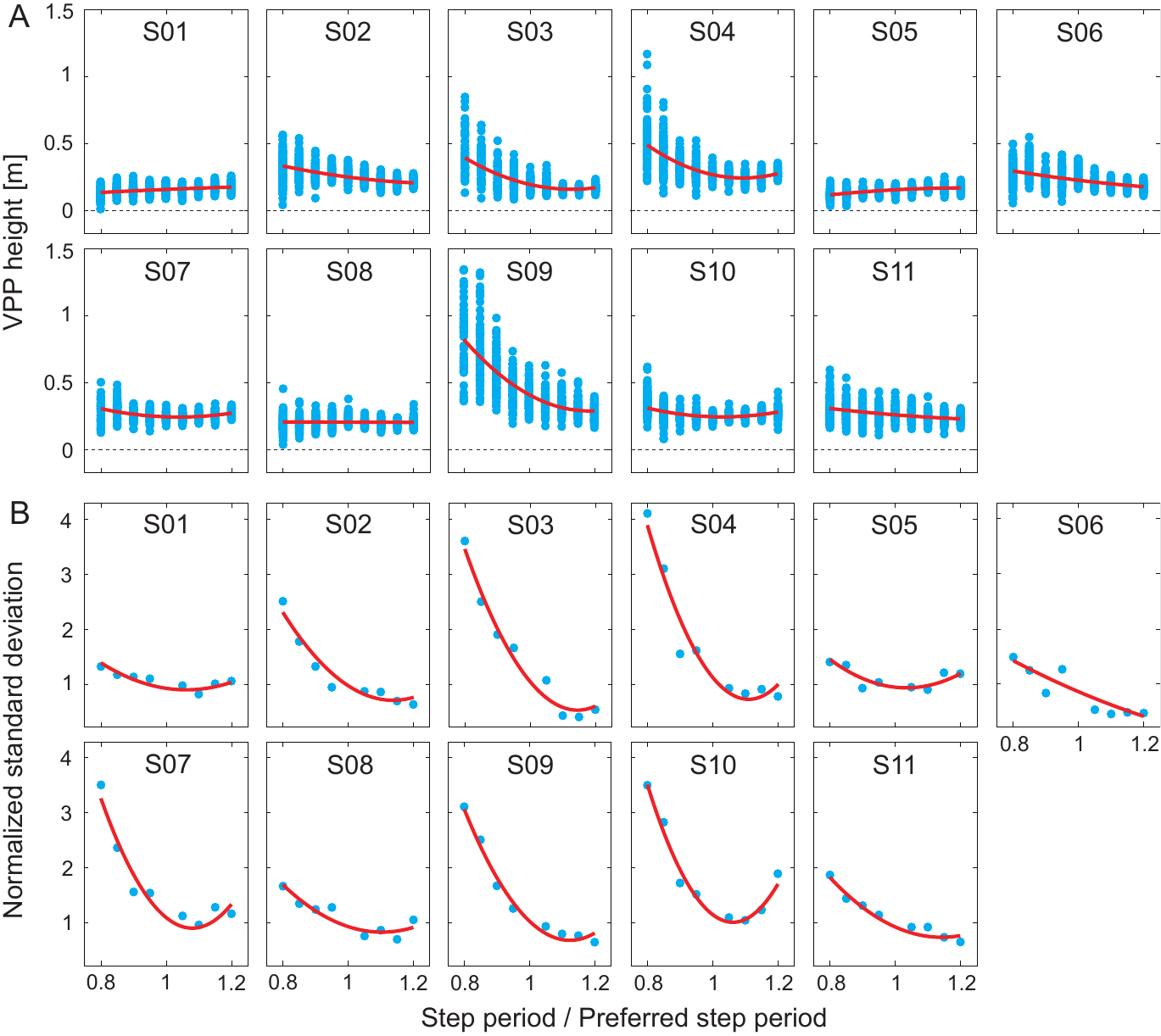}\vspace{-2mm}

\caption{VPP height and its variability across step-period conditions for all participants (S01--11). A. Individual step-wise VPP heights and participant-specific regression curves obtained from the linear mixed-effects model fitted to the mean VPP heights for each participant and step-period condition. B. Normalized standard deviation of VPP height and regression curves obtained from the linear mixed-effects model.}\vspace{-5mm}
\label{verification}
\end{center}
\end{figure*}

Figure~S\ref{verification}A shows the VPP heights for all participants (S01--11) under each step-period condition.
All VPP data satisfying the criterion $R^2\geq0.8$ are plotted.

We applied the linear mixed-effects model given by Eq.~(\ref{LMM}) to VPP height, using the centred step-period ratio $X_j$ as a predictor, with fixed effects and participant-specific random effects, and including terms up to the second order in $X_j$.
Figure~S\ref{verification}A shows the VPP heights and regression curves obtained from the model for each participant, and Table~S\ref{table_VPP} shows the estimated fixed-effect coefficients, their standard errors (SEs), and $p$ values.
The coefficient of the linear term, $\Gamma_1$, was significantly negative ($\Gamma_1=-0.29$, $\mathrm{SE}=0.13$, $p=0.026$), whereas the coefficient of the quadratic term, $\Gamma_2$, was significantly positive ($\Gamma_2=1.06$, $\mathrm{SE}=0.42$, $p=0.014$).
The regression curve obtained from these fixed-effect coefficients ($\hat{\eta}=0.24-0.29(R-1)+1.06(R-1)^2$) showed that, over most of the range of step periods examined in the experiment, VPP height decreased with increasing step period, with the rate of decrease becoming progressively smaller as step period increased.
However, at longer step periods, VPP height began to increase slightly.

\begin{table}[t]
\begin{center}
\caption{Estimated fixed-effect coefficients for VPP height.
SE, standard error.}
\label{table_VPP}
\begin{tabular}{cccc} \thline
Coefficient & Estimate & SE & $p$ value \\ \hline
$\Gamma_0$ & 0.24 & 0.02 & $<0.001$ \\
$\Gamma_1$ & -0.29 & 0.13 & 0.026 \\
$\Gamma_2$ & 1.06 & 0.42 & 0.014 \\ \thline
\end{tabular}
\end{center}
\end{table}


We further examined the effect of step period on the variability of VPP height.
For each participant, the standard deviation of VPP height was calculated for each step-period condition and normalized by the standard deviation at the preferred step period (100\% condition).
The 100\% condition was used only as the reference for normalization and was excluded from the statistical analysis of the normalized standard deviation.
As in the analysis of VPP height, we applied a linear mixed-effects model to the resulting normalized standard deviation, using the centred step-period ratio $X_j$ as a predictor, with fixed effects and participant-specific random effects, and including terms up to the second order in $X_j$.
Figure~S\ref{verification}B shows the normalized standard deviations and regression curves obtained from the model for each participant, and Table~S\ref{table_VPPSV} shows the estimated fixed-effect coefficients, their SEs, and $p$ values.
The coefficient of the linear term, $\Lambda_1$, was significantly negative ($\Lambda_1=-3.79$, $\mathrm{SE}=0.72$, $p<0.001$), whereas the coefficient of the quadratic term, $\Lambda_2$, was significantly positive ($\Lambda_2=17.9$, $\mathrm{SE}=3.86$, $p<0.001$).
The regression curve obtained from these fixed-effect coefficients ($\hat{\sigma}=1.00-3.79(R-1)+17.9(R-1)^2$) showed that, over most of the range of step periods examined in the experiment, the variability of VPP height decreased with increasing step period, with the rate of decrease becoming progressively smaller as step period increased.
However, at longer step periods, the variability of VPP height began to increase slightly.

\begin{table}[t]
\begin{center}
\caption{Estimated fixed-effect coefficients for the normalized standard deviation of VPP height.
SE, standard error.}
\label{table_VPPSV}
\begin{tabular}{cccc} \thline
Coefficient & Estimate & SE & $p$ value \\ \hline
$\Lambda_0$ & 1.00 & 0.04 & $<0.001$ \\
$\Lambda_1$ & -3.79 & 0.72 & $<0.001$ \\
$\Lambda_2$ & 17.9 & 3.86 & $<0.001$ \\ \thline
\end{tabular}
\end{center}
\end{table}

\newpage
\clearpage

\section*{Supplementary Movies}

\subsection*{S1. Postural instability with the VPP below the CoM}

Simulation of the TSLIP model corresponding to Fig.~\ref{parameterize}E ($\eta=-0.2$~m).
The centre of oscillation of the trunk angle progressively diverges in one direction, eventually leading to a fall.

\subsection*{S2. Postural instability due to parametric resonance}

Simulation of the TSLIP model corresponding to Fig.~\ref{parameterize}F ($\eta=0.5$~m).
Despite the VPP being located above the CoM, the amplitude of the trunk oscillations progressively increases through parametric resonance, eventually leading to a fall.

In both movies, the coloured circle indicates the VPP, and the cyan arrows represent the ground reaction forces.
The right panel shows the corresponding time course of the trunk angle.



\end{document}